\documentclass[aps,
    prx,
    twocolumn,
    longbibliography,
    nofootinbib]{revtex4-2}
    \usepackage{adjustbox}
    \usepackage{graphicx}
    \usepackage{bm}
    \usepackage{physics}
    \usepackage[dvipsnames]{xcolor}
    \usepackage{enumitem}
    \usepackage{amsmath,amsthm, amssymb}
    \usepackage{mathrsfs,dsfont}
    \usepackage[normalem]{ulem}
    \usepackage{natbib}
    \usepackage{bbm}
    \usepackage{comment}
    \usepackage{algorithm}
    \usepackage{algpseudocode}
    \usepackage[colorlinks=true]{hyperref}
    \hypersetup{
        pdftitle={Nonreciprocal Trees},
        citecolor=ForestGreen,
        linkcolor=red,
        urlcolor=cyan
    }
    \usepackage{xfrac}
    \usepackage{tikz}
    \usepackage{framed}
    \usetikzlibrary{decorations.pathreplacing}
    \usetikzlibrary{decorations.pathreplacing, calc}
    \usepackage{pgfplots}
    \pgfplotsset{compat=1.18}
    
    \usepackage[caption=false]{subfig}
    
    \definecolor{shieldcol}{RGB}{255,213,79}

    \def\equationautorefname~#1\null{Eq.~(#1)\null}

    \newcommand{\appref}[1]{\hyperref[#1]{App.~\ref*{#1}}}

    \newcommand{\shieldspin}[1]{%
    \begin{tikzpicture}[baseline={([yshift=-0.6ex]n.center)},
        every path/.style={line width=0.8pt}]
      \coordinate (n) at (0,0);
      \draw (n) -- ++(0,0.50);                                    % bond to parent
      \foreach \a in {-0.33,0,0.33} \draw (n) -- ++(\a,-0.48);    % bonds to 3 children
      \node[circle, draw=black, fill=#1!70!black, minimum size=3.6mm, inner sep=0pt] at (n) {};
      \draw[shieldcol, line width=1pt] (n) circle (0.21cm);       
    \end{tikzpicture}}

\begin{document}
    \title{An Intrinsically Active Ordered Phase on a Tree}
    \author{Zac Tobias}
    \author{Charles Stahl}
    \author{Vedika Khemani}
    \affiliation{Department of Physics, Stanford University, Stanford, California 94305}

    \begin{abstract}
    We introduce a simple, spatially uniform nonreciprocal majority-vote rule on the Cayley tree that stabilizes long-range order (LRO) that cannot exist in equilibrium. 
    The Ising model on a tree with free boundary conditions, like  its one-dimensional counterpart, cannot host LRO in thermal equilibrium because it has no loops, so arbitrarily large domains can be flipped at a finite energy cost.  This also limits memory times in both the chain and the tree  to at most polynomial in the number of spins $N_s$, with memory loss on the tree driven by fluctuations at its extensive boundary.
    The possibility of overcoming such obstructions with active dynamics has a long history  in one dimension, but known constructions involve complicated rules that either vary in space and time or require extremely large local state spaces.
    In contrast, we show that the Cayley tree provides an alternative setting in which a much simpler rule suffices: each spin just weights its parent by a factor $R$ relative to each of its $K$ children. 
    For $R>1$, the dynamics is nonreciprocal and suppresses the inward propagation of errors, while $R< K$ preserves bulk erosion. The dynamics exhibits a rich hierarchical structure governed by nested, flipped subtrees growing and shrinking. 
    Exploiting the self-similarity of these processes, we develop a self-consistent model that predicts an ordered phase with a strong
    emergent separation of timescales between successive generations, 
    spontaneous magnetization, long-range correlations extending to the leaves, and a stretched-exponential memory time $\tau_{\mathrm{mem}} \sim\exp(aN_s^b)$, with $b=\log_K R$.  
    Numerical simulations support this picture and reveal a continuous transition out of the ordered phase. 
    Our results demonstrate how simple local active dynamics can overcome geometric obstructions to equilibrium ordering.
    \end{abstract}

    \maketitle
    
    \section{Introduction}

    Active dynamics evade equilibrium constraints on ordered phases using \emph{nonreciprocal} interactions~\cite{Marchetti2013, Fruchart2021, Fruchart2026Nonreciprocity}, which cannot arise from thermal dynamics. This happens in two qualitatively different ways: active dynamics can extend an equilibrium ordered phase to regimes where it cannot exist in equilibrium, or it can create order that cannot exist in equilibrium at all. Toom's rule~\cite{Toom1980, Bennett1985} is a paradigmatic example of the former. The two-dimensional (2d) Ising model has a $\mathbb{Z}_2$ ordered phase at  low temperatures, but only in the absence of a symmetry breaking magnetic field. In Toom's rule, with error rate and bias playing the roles of temperature and field, respectively, the $\mathbb{Z}_2$ ordered phase extends to nonzero bias, but the type of order is the same as in equilibrium. 
    
    \begin{figure}[]
    \centering
    \includegraphics[]{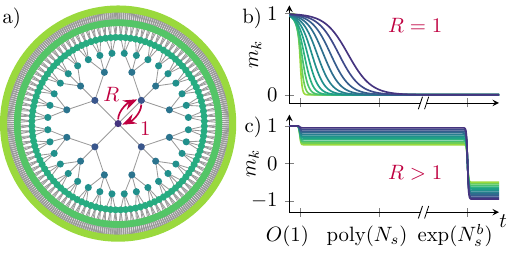}
    \caption{We consider dynamics on the Cayley tree (a), where the influence on a spin from its parent is $R$ times larger than the influence from its children. For $R=1$ (b), these dynamics are reciprocal and mimic the dynamics of the Ising model on a tree. In a typical run starting from magnetization $m_k=1$ for all generations $k$, the magnetizations continuously decay to zero, with the leaf spins (lightest color) relaxing quickly and higher generations (darker colors) relaxing more slowly. In contrast, for $R>1$ (c), the magnetizations relax to nonzero plateaus for all $k$, including the leaves, and remain there for a stretched-exponentially long time until a sharp collective reversal, signifying intrinsically nonequilibrium LRO.}
    \label{fig:decays}
    \end{figure}
    
    We focus here on the latter possibility: order that is forbidden in equilibrium. One example is flocking~\cite{Toner1995, Toner1998, Toner2005}, which breaks a continuous symmetry in the continuum in 2d and is forbidden in equilibrium by the Mermin-Wagner theorem~\cite{MerminWagner}. 
    Lattice systems with discrete symmetries are an important setting that is less well understood.
    The existence of pointlike domain walls means there is no order in equilibrium in 1d~\cite{Landau, vanhove1950integrale}. Constructions of local active dynamics that overcome these limitations in 1d are known, but at the cost of simplicity. Tsirelson's automaton~\cite{Tsirelson} has intricate rules that vary in time and space, while G\'acs's construction~\cite{Gacs1986, Gacs2001} defies understanding. 
    Understanding these examples is timely because they each have inspired recent work on constructing models of local \emph{quantum} error correction~\cite{Balasubramanian2026, Duennweber2026}.

    Here, we present \emph{simple} and \emph{spatially uniform} active dynamics that create nonequilibrium order on a tree.
    Our model lives on a Cayley tree, shown in \autoref{fig:decays}(a), which is structurally similar to a 1d line in that both have no loops. Indeed, it is this lack of loops that is responsible for the lack of long-range order (LRO) in both cases~\cite{Peierls1936, Eggarter1974}. In the nonreciprocal dynamics that we consider, each spin influences its children more strongly than its parent by a factor $R$. In reciprocal dynamics, with $R=1$ as in \autoref{fig:decays}(b), leaf spins lose their magnetization quickly, and a wave of disorder continually moves towards the root. Instead, when $R>1$ as in \autoref{fig:decays}(c), the dynamics display LRO, with large correlations between distant spins and multiple steady states with (stretched) exponentially long lifetimes. The simplicity of our construction and the tractability of its analysis both benefit from the recursive structure of the tree, a feature that has proven fruitful in many-body physics more broadly through cavity methods, mean-field treatments, and tree tensor networks~\cite{Bethe1935, Mezard2001Bethe, Kanoria2011Majority, Shi2006Tree}.

    The model that we introduce possesses a low-noise phase with long-range order (LRO).
    Conventionally, phases of matter with LRO spontaneously break symmetries by developing a local order parameter $m(x)$\footnote{For a generic symmetry group $G$, the order parameter could instead be vector- or tensor-valued, but the following statements still hold, suitably modified.}. In the trivial (symmetric) phase, $m(x)=0$ everywhere, up to fluctuations. In the LRO phase, different values of the order parameter label different ordered states, leading to three diagnostics of LRO. 
    First, the spontaneous magnetization is nonzero, meaning that the system spontaneously chooses one of the ordered states, even in the absence of an external magnetic field.
    Second, correlation functions $C(x,y)= \langle m(x) m(y) \rangle$ do not decay at large $|x-y|$, so that the system is in the same ordered state everywhere. 
    Third, there is a long memory time (arising from free-energetic barriers in equilibrium) meaning that the transition time between states with different values of $m(x)$ diverges as a stretched exponential in the system size. 
    As a result, the system stays in one ordered state until rare events make the entire system spontaneously switch to a different ordered state, as illustrated in \autoref{fig:decays}(c).
    LRO therefore serves as a diagnostic of phase transitions and as a mechanism for information storage.

    None of these happen in the Ising model on a Cayley tree with free boundary conditions, at any temperature. 
    First, the spontaneous global magnetization vanishes at all temperatures~\cite{Eggarter1974, Morita1975}. 
    Second, because there are no loops on the tree, correlation functions always decay exponentially to zero~\cite{Peierls1936, Eggarter1974}.
    Third, the memory time of the Ising model on the tree diverges logarithmically in the number of spins $N_s$ below a temperature $T_\text{mem}$, and polynomially below the spin-glass temperature $T_\text{SG} <T_\text{mem}$~\cite{Martinelli_2004, Berger2005}, but never diverges as a (stretched) exponential in $N_s$.\footnote{There are other diagnostics that distinguish the various memory phases on the tree, but these are not diagnostics of LRO. For example, the root-to-leaf susceptibility $\chi_\text{rtl}$, defined via the response of the root spin to a field on the leaves~\cite{Morita1975}, diverges in the low-temperature phase. Similarly, reconstruction, or the ability to infer the root spin from the leaves, becomes possible below the spin-glass transition~\cite{Evans2000, Mezard_2006}. However, these are highly nonlocal objects and do not probe a local order parameter.}

    The memory failure and the lack of LRO are both caused by fluctuations at the leaf spins. In negatively curved space the size of the boundary scales linearly with the size of the bulk, so a finite fraction of the spins are always leaf spins, where errors form and then flow towards the root. For example, in the spin-glass phase, the magnetization at the leaves vanishes at short times and disorder propagates inward, see \autoref{fig:decays}(b). On the other hand, random regular graphs, which locally look like trees, have neither of these problems because they have no leaves. They do have thermodynamic phase transitions~\cite{Dembo2010}, below which the steady states order and the memory time scales exponentially in $N_s$~\cite{Mossel2013}. 
    Much of the previous work on nonequilibrium spin dynamics on trees has similarly considered systems without a fluctuating boundary: either infinite trees without leaves~\cite{BramsonGray2021, Kimura2019, LammersToninelli2024, DingHuang2025} or directed Cayley trees with fixed leaf spins~\cite{GodrecheBray2009}. We focus, in contrast, on stabilizing LRO throughout the tree against fluctuations at its extensive boundary.

    Motivated by the recognition of the leaves as the source of errors, in \autoref{sec:theCA} we construct the \emph{nonreciprocal majority vote} on the tree, a local majority vote dynamics in which each spin weights its parent spin by a factor $R$ relative to its $K$ children. For $R > 1$ the rule is nonreciprocal, with unequal influence in the two directions along each bond,\footnote{This also implies that it cannot arise from a globally bounded energy function.} and pushes errors back to the leaves. Making $R$ too large is problematic, however, because isolated errors in the bulk can propagate outward across the entire tree. Instead, when $R < K$ it can also correct errors in the bulk, leaving a finite range of $R$ where the dynamics succeeds.

    Despite the simplicity of the microscopic rule, the dynamics exhibits a rich hierarchical structure. The fixed points of the deterministic rule consist of nested, flipped subtrees, and at low noise the dynamics are governed by these subtrees growing and shrinking. These processes are self-similar across generations, and in \autoref{sec:CA_dynamics_arguments}, we develop a self-consistent model based on the assumption that successive generations evolve on widely separated timescales. 
    For $R>1$, the model predicts a double-exponential suppression of the effective error rate $\epsilon_k$ at generation $k$,
    \begin{equation}
    \log(\epsilon_{k-1}/\epsilon_{k})\sim R^k,
    \end{equation}
    and recovers an increasingly strong separation of timescales between successive generations, thereby justifying its starting assumption. For $R=1$, the model fails to be self-consistent, making self-consistency an inherently active feature.

    Our self-consistent analysis predicts the existence of an ordered phase at low noise that satisfies the three diagnostics of LRO. 
    First, spontaneous magnetization develops in every generation, including the leaves, and the entire tree remains in an ordered state, punctuated by rare collective reversals on a timescale $\tau_{\rm mem}$, as illustrated in \autoref{fig:decays}(c).
    Second, correlations approach a nonzero plateau at large distances, even between leaf spins.
    Third, the memory time diverges as
    \begin{equation}
        \tau_{\rm mem} \sim e^{a N_s^b}, \quad b = \log_K(R),
    \end{equation}
    which is a parametric improvement over the polynomial upper bound for Glauber dynamics on the tree~\cite{Martinelli_2004, Berger2005}.
    Note that $R<K$ implies $b<1$, so the scaling is necessarily stretched-exponential.
    Thus, the active dynamics not only enhance the memory time but also stabilize LRO throughout the tree, in a geometry where the equilibrium Ising model cannot order at any nonzero temperature, making this an \emph{intrinsically active phase}.

    We numerically confirm these predictions in Sec.~\ref{sec:numerics}. The spontaneous magnetization vanishes continuously at a critical noise rate, allowing us to discuss critical phenomena. Although the phase transition is intrinsically nonequilibrium, the critical exponents are close to simple fractions ($\beta \simeq \nu \simeq \frac{1}{2}$).

    In Sec.~\ref{sec:bias}, we show that our construction is unstable to biased noise, but only above a system size that diverges as the bias goes to zero.  Any nonzero bias introduces a finite lengthscale beyond which the memory time does not grow. Whether the rule can be modified to be stable at nonzero bias, like Toom's, is the most natural question our work leaves open.

    We conclude in \autoref{sec:discussion} with some outlook and possible extensions to quantum problems on tree-like geometries, and how they can be realized in near-term quantum devices. Indeed, there is growing independent experimental and theoretical interest in many-body physics on non-Euclidean geometries with sparse connectivity. Such geometries, specifically on expander graphs and in hyperbolic space, have been useful in creating good quantum error-correcting codes~\cite{Breuckmann2016, Breuckmann2021, Panteleev2021, Leverrier2022}, and realizing new phases of many-body quantum systems~\cite{Anshu2023, Hong2025, Yin2025, Placke2024, rakovszky2024defining, Placke2025-nv, DeRoeck2025}. Furthermore, emerging quantum platforms are capable of realizing these structures through long-range connectivity and reconfigurable geometry~\cite{Bentsen2019, Periwal2021, Bluvstein2022, Bluvstein2024}. 
    These developments motivate exploring the potential of simple active dynamics to stabilize nonequilibrium order and protect information on non-Euclidean geometries.

    \section{The Cellular Automaton on the tree} \label{sec:theCA}
    
    In this section, we introduce and analyze the nonreciprocal majority vote dynamics. We describe the dynamics as a \emph{cellular automaton} (CA), a spatially uniform rule that updates each spin as a function of its neighbors. The goal 
    of this construction is to engineer an active dynamical rule that suppresses the boundary-induced instabilities responsible for the limited memory times observed under detailed-balance obeying dynamics, while preserving robust behavior in the bulk of the system.
    
    We begin in \autoref{sec:CA_motivation} by revisiting the mechanism of memory loss under Glauber dynamics, which motivates the parent-biased form of the update rule. After defining the CA in \autoref{sec:CA_definition}, we establish in \autoref{sec:CA_bulk_eroder} that it is a \emph{bulk eroder}, and invoke Toom's 
    theorem to argue that the bulk dynamics supports a robust memory phase. The 
    remaining subsections concern the dynamics in the low-noise regime: in 
    \autoref{sec:CA_fixed_points} we characterize the fixed points of the 
    deterministic CA, showing that they correspond to (partially) flipped subtrees. Finally in \autoref{sec:CA_subtree_dynamics} we discuss the mechanisms by which flipped subtrees can grow and shrink, which are the elementary dynamical processes that underlie the self-consistent model of the CA dynamics presented in
    \autoref{sec:CA_dynamics_arguments}.
    
    \subsection{Motivation behind the CA}
    \label{sec:CA_motivation}

    As discussed in the introduction, the Ising model on a tree with open boundary conditions 
    undergoing Glauber dynamics exhibits three distinct dynamical phases, characterized by different scalings of the memory time. In the low-temperature phase, for temperatures $T < T_{\mathrm{SG}}$, the mixing time grows polynomially with the number of spins, $N_s$. This behavior is fundamentally different from that observed on random regular graphs (RRGs), which are locally tree-like but exhibit exponentially large mixing times under Glauber dynamics~\cite{Mossel2013, Can2021}. This distinction can be traced to the presence of a boundary in the tree geometry: errors nucleate near the leaves and propagate inward towards the root under dynamics that obey detailed balance. 
    Noting this, a natural way to adapt a majority vote CA is for each node to weight its parent's state more than its children's states when performing its updates. 
    
    However, we have to be careful. If we weight the parents too heavily, then any random fluctuation at a node will propagate outward. Thus, we want to make sure that the CA can correct errors in the bulk as well as at the leaves. 
    To sharpen this notion, consider the process of \emph{erosion}, by which a finite island of flipped spins is modified to match the sea of spins around them. 
    A linear eroder is a CA that eliminates any finite region of minority spins in an amount of time that is linear in the diameter of the region. 
    Since the CA acts locally, linear erosion is the best it can do. In fact, the reciprocal majority vote ($R=1$) can already linearly erode islands that are away from the leaves. We want to preserve this property in our nonreciprocal majority vote.

    Furthermore, linear erosion is an essential ingredient in Toom's theorem, along with monotonicity.\footnote{A CA with local update rule $f_i$ is monotonic if it preserves the ordering of configurations: if $\sigma_j\le\sigma'_j$ at every site $j$, then $f_i(\sigma)\le f_i(\sigma')$ at every site $i$.} 
    Toom's stability theorem establishes stability of synchronous monotone eroders on Euclidean lattices~\cite{Toom1980}, and extensions to asynchronous dynamics and more general settings require additional care~\cite{gray1999toom, swart2026peierls}. Stability of noisy majority-vote dynamics on infinite regular trees without boundaries has also been established directly~\cite{BramsonGray2021, DingHuang2025}.
    This further highlights that a lack of memory on a tree under reciprocal dynamics is entirely a result of boundary effects at the leaves.

    Bearing this in mind, we seek a CA which acts in two complementary ways. First, it should suppress the inward propagation of errors from the boundary. Second, it should act as an eroder in the bulk of the tree -- meaning that, neglecting boundary effects, the bulk dynamics remain stable. We refer to this property as \emph{bulk erosion}. This generalizes the standard notion of an eroder by requiring only erosion in the bulk of the graph. If boundary effects are suppressed sufficiently well, and the CA successfully acts as a bulk eroder, one may expect it to exhibit a stable memory phase analogous to that of an RRG.
    
    Since errors propagate inwards from the leaves, a natural candidate for a CA is one in which each spin is more strongly influenced by its parent than by its children. We refer to it as the \emph{nonreciprocal majority CA}.

    \subsection{Defining the nonreciprocal majority CA}
    \label{sec:CA_definition}
    We consider a Cayley tree $\mathcal{T}_K(N_g)$ with branching ratio $K\geq 2$ and $N_g$ generations. We label the generations so that the leaves are in generation $1$ and the root is in generation $N_g$. Ising spins $\sigma_i \in \{\pm 1\}$ are placed on the sites of the tree. The total number of sites is given by
    \begin{equation}
        N_s = 1 + (K+1)\frac{K^{N_g-1}-1}{K-1}.
    \end{equation}
    We denote a spin configuration by $\sigma \in \{\pm 1\}^{N_s}$. Each site is either the root, a leaf, or a bulk site: the root has no parent and $K+1$ children, leaves have no children, and every bulk site has one parent and $K$ children. The local neighborhood of a bulk site in a $K=4$ tree is shown below,
    \begin{equation} \label{eq-local_tree_structure}
        \adjustbox{valign=c, scale=0.9}{\begin{tikzpicture}[
    bnode/.style={circle, draw=black, fill=blue!70!black, minimum size=8mm, inner sep=0pt},
    rnode/.style={circle, draw=black, fill=red!70!black,  minimum size=8mm, inner sep=0pt},
    gnode/.style={circle, draw=black, fill=green!60!black, minimum size=8mm, inner sep=0pt},
    every path/.style={thick},
]
\node[rnode] (root) at (0,3.2) {};
\node[bnode] (mid) at (0,1.6) {};
\draw (root) -- (mid);
\node[gnode] (c1) at (-2.25,0) {};
\node[gnode] (c2) at (-0.75,0) {};
\node[gnode] (c3) at (0.75,0) {};
\node[gnode] (c4) at (2.25,0) {};
\draw (mid) -- (c1);
\draw (mid) -- (c2);
\draw (mid) -- (c3);
\draw (mid) -- (c4);
\end{tikzpicture}}
    \end{equation}
    with the bulk site in blue, its parent in red, and its children in green. For a given site $i$, we denote the set of its children by $\mathsf{ch}(i)$ and its parent by $\mathsf{pa}(i)$. For a spin configuration at time $t$, denoted $\sigma(t)$, we define the local field
    \begin{equation}
        h_i(t) = R\,\sigma_{\mathsf{pa}(i)}(t) + \sum_{j \in \mathsf{ch}(i)} \sigma_j(t),
        \label{eq:local_field}
    \end{equation}
    where $R \in \mathbb{Z}^+$, $\sigma_{\mathsf{pa}(i)}(t) = 0$ for the root, and $\mathsf{ch}(i) = \emptyset$ for all leaves. The deterministic CA update rule is then
    \begin{equation}
        \sigma_i(t+1) := f_i\bigl(\sigma(t)\bigr) =
        \begin{cases}
            \operatorname{sgn}(h_i(t)), & h_i(t) \neq 0, \\[4pt]
            \sigma_i(t), & h_i(t) = 0.
        \end{cases}
        \label{eq:sync_deterministic_CA}
    \end{equation}
    An asynchronous generalization is defined by choosing a single site $i_{\rm rand}$ at random at each time step $t \in \mathbb{Z}/N_s$ and updating it according to \autoref{eq:sync_deterministic_CA}, while all others remain unchanged:
    \begin{equation}
        \sigma_i\!\left(t+\tfrac{1}{N_s}\right) =
        \begin{cases}
            f_i(\{\sigma_j(t)\}), & i = i_{\rm rand}, \\[4pt]
            \sigma_i(t), & \text{otherwise}.
        \end{cases}
        \label{eq:async_deterministic_CA}
    \end{equation}
    Each spin therefore updates on average once per time step. Under the action of noise, the CA becomes a probabilistic cellular automaton (PCA). Noise is incorporated by independently randomizing each spin at each update step:
    \begin{equation}\label{eq:noise}
        \tilde{f}_i\bigl(\sigma(t)\bigr) =
        \begin{cases}
            f_i\bigl(\sigma(t)\bigr), & \text{with probability } 1-T, \\[4pt]
            \pm 1, & \text{each with probability } \dfrac{T}{2},
        \end{cases}
    \end{equation}
    where $T \in [0,1]$ is the noise strength, which is analogous to temperature in the Ising model.  This construction applies to both the synchronous and asynchronous  variants.

    The parameter $R \geq 1$ controls the relative weight of the parent spin in the majority vote: for $R = 1$ each neighbor contributes equally, while for $R > 1$ the parent spin is weighted more heavily than any individual child, introducing a directional bias up the tree that acts to suppress the inward propagation of errors.

    One can also verify that the update rule is monotone. Consider two spin configurations denoted by $\sigma$ and $\sigma'$. 
    If $\sigma_j \leq \sigma_j'$ for all sites $j$, then $h_i(\sigma) \leq h_i(\sigma')$, immediately implying $f_i(\sigma) \leq f_i(\sigma')$, so that the ordering of configurations is preserved under the dynamics.

    \subsection{Bulk eroder properties of the CA}
    \label{sec:CA_bulk_eroder} 
    On a tree, the presence of a boundary means the CA cannot be an eroder everywhere --- as we discuss in \autoref{sec:CA_fixed_points}, configurations which contain flipped subtrees of spins are fixed points of the deterministic dynamics and are therefore never eroded. We instead work with the weaker notion of a \emph{bulk eroder}: a CA that erodes any finite set of flipped spins away from the leaves. 
    
    For the CA defined in \autoref{eq:sync_deterministic_CA}, one can show that it is a bulk linear eroder provided $R < K$. To see this, consider a connected domain of flipped spins entirely contained in the bulk, and define its boundary as the set of flipped spins having at most one flipped nearest neighbor. An example of such a configuration is
    \begin{equation*}
        \centering
        \resizebox{0.8\linewidth}{!}{\begin{tikzpicture}[
    every path/.style={thick},
]
% radii for each generation
\def\rA{1.6}
\def\rB{3.0}
\def\rC{5.2}
% ---- color lookups ----
% gen-1 color, based on branch index i: 0=right, 1=top, 2=left, 3=bottom
\newcommand{\genonecolor}[1]{%
    \ifcase#1 red!70!black\or red!70!black\or red!70!black\or red!70!black\fi
}
% gen-2 color, based on (parent index i, child offset index jj)
% jj: 0 = -30 offset, 1 = straight, 2 = +30 offset
\newcommand{\gentwocolor}[2]{%
    \ifcase#1
        \ifcase#2 blue!70!black\or blue!70!black\or red!70!black\fi
    \or
        \ifcase#2 red!70!black\or red!70!black\or blue!70!black\fi
    \or
        \ifcase#2 blue!70!black\or red!70!black\or blue!70!black\fi
    \or
        \ifcase#2 blue!70!black\or blue!70!black\or blue!70!black\fi
    \fi
}
% gen-3 (leaf) color -- all leaves are blue now
\newcommand{\leafcolor}[3]{blue!70!black}
% ---- root ----
\node[circle, draw=black, fill=red!70!black, minimum size=7mm, inner sep=0pt] (g0) at (0,0) {};
% ---- generation 1: K = 4 children of the root ----
\foreach \i in {0,1,2,3} {
    \pgfmathsetmacro{\angA}{\i*90}
    \node[circle, draw=black, fill=\genonecolor{\i}, minimum size=7mm, inner sep=0pt] (g1-\i) at (\angA:\rA) {};
    \draw (g0) -- (g1-\i);
    % ---- generation 2: each gen-1 node has K-1 = 3 children ----
    \foreach \j [count=\jj from 0] in {-1,0,1} {
        \pgfmathsetmacro{\angB}{\angA + \j*30}
        \node[circle, draw=black, fill=\gentwocolor{\i}{\jj}, minimum size=7mm, inner sep=0pt] (g2-\i-\jj) at (\angB:\rB) {};
        \draw (g1-\i) -- (g2-\i-\jj);
        % ---- generation 3 (leaves): each gen-2 node has K-1 = 3 children ----
        \foreach \k [count=\kk from 0] in {-1,0,1} {
            \pgfmathsetmacro{\angC}{\angB + \k*10}
            \node[circle, draw=black, fill=\leafcolor{\i}{\jj}{\kk}, minimum size=5.5mm, inner sep=0pt] (g3-\i-\jj-\kk) at (\angC:\rC) {};
            \draw (g2-\i-\jj) -- (g3-\i-\jj-\kk);
        }
    }
}
% ---- dashed-circle highlights around specific standout nodes ----
\draw[dashed, gray] (g1-3) circle (5mm);      % bottom gen-1 node
\draw[dashed, gray] (g2-2-1) circle (5mm);    % left gen-2 node (straight)
\draw[dashed, gray] (g2-0-2) circle (5mm);    % right gen-2 node (+30 offset)
\draw[dashed, gray] (g2-1-0) circle (5mm);    % top gen-2 node (-30 offset)
\draw[dashed, gray] (g2-1-1) circle (5mm);    % top gen-2 node (straight)
\end{tikzpicture}}
    \end{equation*}
    where the boundary spins are circled.

    Note that under this definition, an isolated flipped spin with  no flipped nearest neighbors is also deemed a boundary spin. It follows that under the deterministic CA, if $R < K$, \emph{all} domain-boundary spins are guaranteed to flip back. As a result, any finite patch of flipped spins in the bulk can \emph{always} be removed in a time bounded by its diameter, and hence the system is a bulk eroder.
    
    To see this, we discuss the possible types of domain-boundary spins, and show that they are deterministically flipped under the CA. We first consider the case of an isolated flipped spin -- a flipped spin which agrees with none of its nearest neighbors. There are three such types of spins: a bulk spin, a leaf spin, and the root. An isolated flipped bulk spin has local field
    \begin{equation}
        h_i(t) =  -(K+R)\sigma_i(t),
    \end{equation}
    an isolated flipped root spin has local field
    \begin{equation}
        h_i(t) =  -(K+1)\sigma_i(t),
    \end{equation}
    and an isolated flipped leaf spin has local field
    \begin{equation}
        h_i(t) =  -R\sigma_i(t).
    \end{equation}
    Since these local fields are negative for all $K$ and $R$, an isolated flipped spin is always deterministically flipped back under the CA.
    We now turn to boundary spins that agree with exactly one nearest neighbor, of which there are again three possible types. The first is a spin that agrees with only its parent,
    \begin{equation*} \label{eq:boundary_parent}
        \adjustbox{valign=c, scale=0.8}{\begin{tikzpicture}[
    bnode/.style={circle, draw=black, fill=blue!70!black, minimum size=8mm, inner sep=0pt},
    rnode/.style={circle, draw=black, fill=red!70!black,  minimum size=8mm, inner sep=0pt},
    every path/.style={thick},
]
\node[rnode] (root) at (0,3.2) {};
\node[rnode] (mid) at (0,1.6) {};
\draw (root) -- (mid);
\node[bnode] (b1) at (-2.25,0) {};
\node[bnode] (b2) at (-0.75,0) {};
\node[bnode] (r1) at (0.75,0) {};
\node[bnode] (r2) at (2.25,0) {};
\node at (0,0) {$\cdots$};
\draw (mid) -- (b1);
\draw (mid) -- (b2);
\draw (mid) -- (r1);
\draw (mid) -- (r2);
\draw[dashed, gray] (mid) circle (6mm);
\end{tikzpicture}}
    \end{equation*}
    giving a local field of
    \begin{equation}
        h_i(t) =  -(K-R)\sigma_i(t).
    \end{equation}
    The second type agrees with only one of its children, and can only appear at the boundary of domains that do not include the root,
    \begin{equation*} \label{eq:boundary_child}
        \adjustbox{valign=c, scale=0.8}{\begin{tikzpicture}[
    bnode/.style={circle, draw=black, fill=blue!70!black, minimum size=8mm, inner sep=0pt},
    rnode/.style={circle, draw=black, fill=red!70!black,  minimum size=8mm, inner sep=0pt},
    every path/.style={thick},
]
\node[bnode] (root) at (0,3.2) {};
\node[rnode] (mid) at (0,1.6) {};
\draw (root) -- (mid);
\node[rnode] (b1) at (-2.25,0) {};
\node[bnode] (b2) at (-0.75,0) {};
\node[bnode] (r1) at (0.75,0) {};
\node[bnode] (r2) at (2.25,0) {};
\node at (0,0) {$\cdots$};
\draw (mid) -- (b1);
\draw (mid) -- (b2);
\draw (mid) -- (r1);
\draw (mid) -- (r2);
\draw[dashed, gray] (mid) circle (6mm);
\end{tikzpicture}}
    \end{equation*}
    with local field 
    \begin{equation}
        h_i(t) = -(K+R-2)\sigma_i(t).
    \end{equation}
    Finally, if the domain boundary lies at the root, the local field is
    \begin{equation}
        h_i(t) =  -(K-1)\sigma_i(t).
    \end{equation}
    As long as $R<K$, each of these local fields is negative, so every domain-boundary spin deterministically flips. Let the diameter of a patch of flipped spins in the bulk be the largest graph distance between any two of its spins. The spins at both ends of a path of this length are themselves boundary spins. Since these flip deterministically under the CA, the patch shrinks ballistically. Any finite patch of flipped spins in the bulk is therefore removed in a time proportional to its diameter, and the CA is a bulk linear eroder.

    Since the CA is monotone, as established in \autoref{sec:CA_definition}, Toom's theorem implies that for $R < K$, in the absence of  effects coming from the leaves, the CA admits a robust memory phase stable under sufficiently weak noise.

    \subsection{The fixed point structure of the CA}
    \label{sec:CA_fixed_points}
    Despite the nonreciprocal majority CA being an eroder in the bulk, the presence of the boundary (the leaf spins) gives rise to nontrivial fixed points --- configurations that are invariant under the deterministic update rule and therefore cannot be eroded. These correspond to flipped or partially flipped subtrees. 
    
    In the low-noise regime $T \ll 1$, these fixed points govern the dynamics of the noisy CA. Noise events deep in the bulk can be neglected, since the bulk eroder property ensures that any finite patch of flipped spins is rapidly removed. The
    coarse-grained dynamics therefore reduces to noise-induced transitions between fixed-point configurations, and understanding these transitions provides a clear picture of how memory failure occurs. We now characterize the structure of these fixed points in detail.
    
    A spin configuration $\sigma$ is a \textit{fixed point} of the deterministic CA if $f_i(\sigma) = \sigma_i$ for every site $i$. To characterize fixed points, it suffices to analyze the local fixed-point  conditions site by site, since the global condition decomposes into local constraints enforced by the CA update rule. From now on we refer to a spin as being either \emph{aligned} or \emph{anti-aligned}. This corresponds to whether it agrees or disagrees with its parent spin, respectively. 
    
    Consider a bulk spin $\sigma_i$ with parent $\sigma_{\mathsf{pa}(i)}$ and $K$ children. We treat separately the case where $\sigma_i$ is aligned with its parent, and the case where it is anti-aligned.

    \medskip
    \noindent\textbf{Case 1: $\sigma_i(t) = \sigma_{\mathsf{pa}(i)}(t)$.}
    Let $\alpha$ denote the number of child spins that are anti-aligned with $\sigma_i$, so that $K - \alpha$ are aligned. The local field is
    
    \begin{equation}
        h_i(t) = \bigl(R + K - 2\alpha\bigr)\,\sigma_i(t).
    \end{equation}
    The fixed-point condition $f_i(\sigma) = \sigma_i$ requires $(R+K-2\alpha) \geq 0$,
    which gives
    
    \begin{equation}
        \alpha \leq \frac{K+R}{2}.
        \label{eq:fp_aligned}
    \end{equation}
    
    \medskip
    \noindent\textbf{Case 2: $\sigma_i(t) = -\sigma_{\mathsf{pa}(i)}(t)$.}
    Let $\beta$ denote the number of children that are anti-aligned with $\sigma_i$. By the same calculation, the fixed-point condition becomes
    \begin{equation}
        \beta \leq \frac{K-R}{2}.
        \label{eq:fp_antialigned}
    \end{equation}
    Combining both cases we schematically have 
    \begin{equation*}
        \centering
        \resizebox{\linewidth}{!}{\begin{tikzpicture}[
    bnode/.style={circle, draw=black, fill=blue!70!black, minimum size=8mm, inner sep=0pt, text=white},
    rnode/.style={circle, draw=black, fill=red!70!black,  minimum size=8mm, inner sep=0pt, text=white},
    every path/.style={thick},
]
%======================= LEFT TREE =======================
\node[bnode] (L-root) at (0,4.2) {};
\node[bnode] (L-mid) at (0,2.4) {\Large $i$};
\draw (L-root) -- (L-mid);
\node[bnode] (L-b1) at (-2.25,0) {};
\node[bnode] (L-b2) at (-0.75,0) {};
\node at (-1.5,0) {$\cdots$};
\node[rnode] (L-r1) at (0.75,0) {};
\node[rnode] (L-r2) at (2.25,0) {};
\node at (1.5,0) {$\cdots$};
\draw (L-mid) -- (L-b1);
\draw (L-mid) -- (L-b2);
\draw (L-mid) -- (L-r1);
\draw (L-mid) -- (L-r2);
\draw[decorate,decoration={brace,amplitude=6pt,mirror}]
    (-2.5,-0.55) -- (-0.5,-0.55) node[midway,yshift=-0.6cm] {\Large $K-\alpha$};
\draw[decorate,decoration={brace,amplitude=6pt,mirror}]
    (0.5,-0.55) -- (2.5,-0.55) node[midway,yshift=-0.6cm] {\Large $\alpha \leq \frac{(K+R)}{2}$};
%======================= RIGHT TREE =======================
\def\dx{6.5}
\node[rnode] (R-root) at (\dx+0,4.2) {};
\node[bnode] (R-mid) at (\dx+0,2.4) {\Large $i$};
\draw (R-root) -- (R-mid);
\node[bnode] (R-b1) at (\dx-2.25,0) {};
\node[bnode] (R-b2) at (\dx-0.75,0) {};
\node at (\dx-1.5,0) {$\cdots$};
\node[rnode] (R-r1) at (\dx+0.75,0) {};
\node[rnode] (R-r2) at (\dx+2.25,0) {};
\node at (\dx+1.5,0) {$\cdots$};
\draw (R-mid) -- (R-b1);
\draw (R-mid) -- (R-b2);
\draw (R-mid) -- (R-r1);
\draw (R-mid) -- (R-r2);
\draw[decorate,decoration={brace,amplitude=6pt,mirror}]
    (\dx-2.5,-0.55) -- (\dx-0.5,-0.55) node[midway,yshift=-0.6cm] {\Large $K-\beta$};
\draw[decorate,decoration={brace,amplitude=6pt,mirror}]
    (\dx+0.5,-0.55) -- (\dx+2.5,-0.55) node[midway,yshift=-0.6cm] {\Large $\beta \leq \frac{(K-R)}{2}$};
\end{tikzpicture}}
    \end{equation*}
    as the two local fixed-point conditions for site $i$.

    For leaf spins, the fixed-point condition reduces to agreement with the parent. For the root, which has no parent ($\sigma_{\mathsf{pa}(\mathrm{root})} = 0$), the fixed-point condition is that the root agrees with at least half of its $K+1$ children. Assembling these local conditions globally, the fixed-point configurations of the CA correspond to (\textit{partially}) \textit{flipped subtrees}, which may themselves contain further flipped sub-subtrees, provided Eqs.~\eqref{eq:fp_aligned}--\eqref{eq:fp_antialigned} are satisfied at every site. 
    
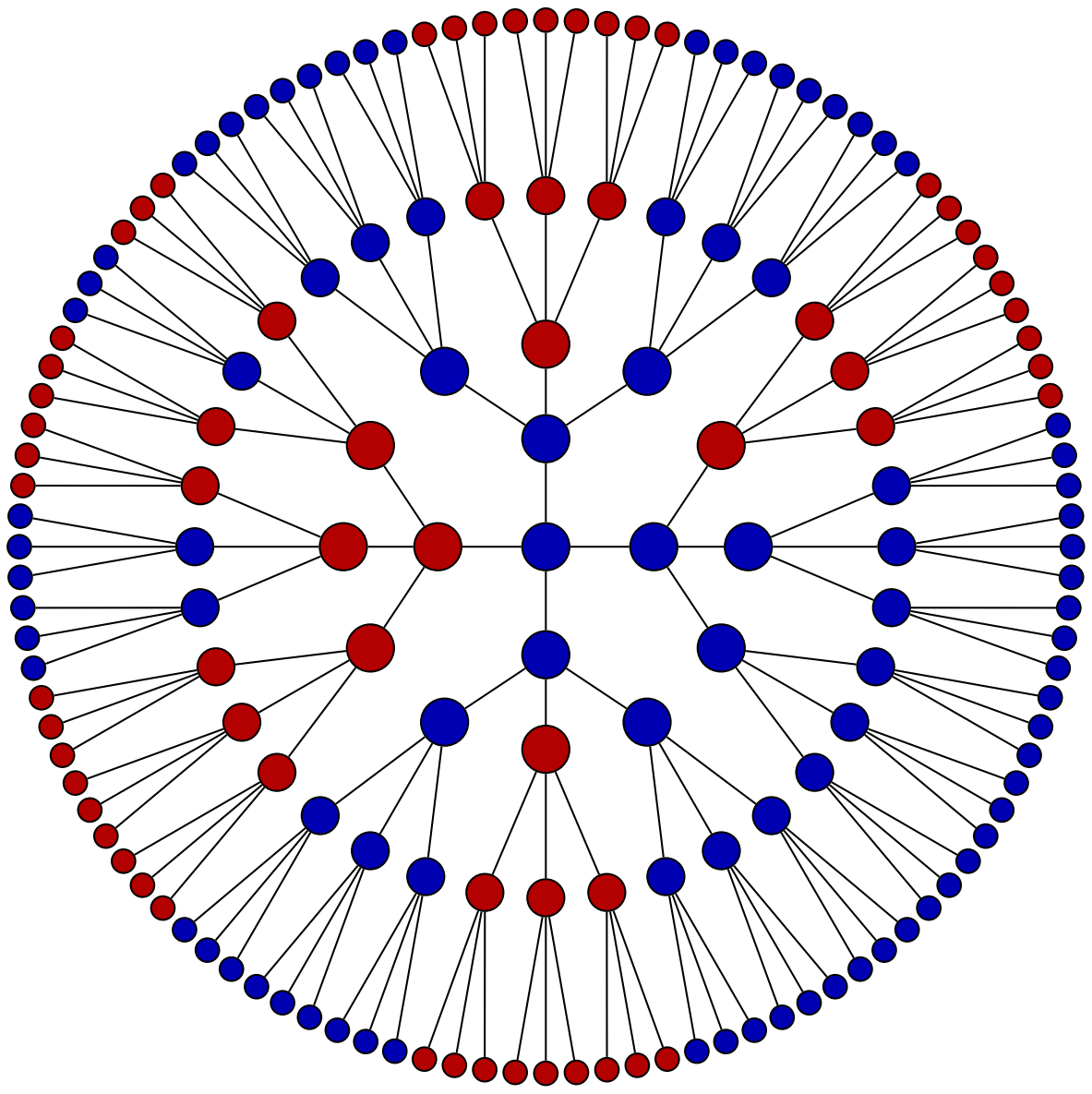
\begin{figure}[htbp]
        \centering
        \resizebox{0.9\linewidth}{!}{\begin{tikzpicture}[
    n0/.style={circle, draw=black, fill=blue!70!black, minimum size=7mm, inner sep=0pt},
    n1/.style={circle, draw=black, fill=blue!70!black, minimum size=7mm, inner sep=0pt},
    n2/.style={circle, draw=black, fill=blue!70!black, minimum size=7mm, inner sep=0pt},
    n3/.style={circle, draw=black, fill=blue!70!black, minimum size=7mm, inner sep=0pt},
    every path/.style={thick},
]
% radii for each generation
\def\rA{1.6}
\def\rB{3.0}
\def\rC{5.2}
\def\rD{7.8}
% color lookup for gen-1 nodes (based on branch index i)
\newcommand{\genonecolor}[1]{%
    \ifnum#1=2 red!70!black\else blue!70!black\fi
}
% color lookup for gen-2 nodes (and default gen-3/gen-4 color)
\newcommand{\gencolor}[2]{%
    \ifnum#1=0
        \ifnum#2=2 red!70!black\else blue!70!black\fi
    \else\ifnum#1=1
        \ifnum#2=1 red!70!black\else blue!70!black\fi
    \else\ifnum#1=2
        red!70!black%
    \else
        \ifnum#2=1 red!70!black\else blue!70!black\fi
    \fi\fi\fi
}
% gen-3 color: same as \gencolor, except three overridden nodes -> blue:
%   (i=2,jj=0,kk=1), (i=2,jj=1,kk=1), and now (i=2,jj=1,kk=2)
\newcommand{\genthreecolor}[3]{%
    \ifnum#1=2
        \ifnum#3=1
            \ifnum#2=2\gencolor{#1}{#2}\else blue!70!black\fi
        \else
            \ifnum#3=2
                \ifnum#2=1 blue!70!black\else\gencolor{#1}{#2}\fi
            \else\gencolor{#1}{#2}\fi
        \fi
    \else\gencolor{#1}{#2}\fi
}
\node[n0] (g0) at (0,0) {};
\foreach \i in {0,1,2,3} {
    \pgfmathsetmacro{\angA}{\i*90}
    \node[circle, draw=black, fill=\genonecolor{\i}, minimum size=7mm, inner sep=0pt] (g1-\i) at (\angA:\rA) {};
    \draw (g0) -- (g1-\i);
    \foreach \j [count=\jj from 0] in {-1,0,1} {
        \pgfmathsetmacro{\angB}{\angA + \j*30}
        \node[circle, draw=black, fill=\gencolor{\i}{\jj}, minimum size=7mm, inner sep=0pt] (g2-\i-\jj) at (\angB:\rB) {};
        \draw (g1-\i) -- (g2-\i-\jj);
        \foreach \k [count=\kk from 0] in {-1,0,1} {
            \pgfmathsetmacro{\angC}{\angB + \k*10}
            \node[circle, draw=black, fill=\genthreecolor{\i}{\jj}{\kk}, minimum size=5.5mm, inner sep=0pt] (g3-\i-\jj-\kk) at (\angC:\rC) {};
            \draw (g2-\i-\jj) -- (g3-\i-\jj-\kk);
            \foreach \l [count=\ll from 0] in {-1,0,1} {
                \pgfmathsetmacro{\angD}{\angC + \l*(10/3)}
                \node[circle, draw=black, fill=\genthreecolor{\i}{\jj}{\kk}, minimum size=3.5mm, inner sep=0pt] (g4-\i-\jj-\kk-\ll) at (\angD:\rD) {};
                \draw (g3-\i-\jj-\kk) -- (g4-\i-\jj-\kk-\ll);
            }
        }
    }
}
\end{tikzpicture}}
        \caption{Example of a fixed-point configuration for $K=3$, $R=2$. }
        \label{fig:fixed_point_configs}
    \end{figure}

    As an example, consider a tree with $K=3$ and $R=2$. For these parameters, $\alpha \leq 5/2$ and $\beta \leq 1/2$. This means that a spin agreeing with its parent can still be a fixed point if it disagrees with up to two of its children, whereas a spin disagreeing with its parent is a fixed point only if all of its children are aligned with it. An example of a nontrivial fixed-point configuration for $K=3$ and $R=2$ is shown in \autoref{fig:fixed_point_configs}.

    \subsection{Subtree states and equivalence classes of fixed points}\label{sec:equiv_class}
    
    In the low-noise regime $T \ll 1$, a spin flips due to noise on a timescale $\tau_{\rm flip} \sim 1/T \gg 1$. A patch of flipped spins with diameter $d$ requires at least $d$ such flips, and therefore arises only on a timescale $\sim T^{-d}$. By contrast, the bulk eroder property (\autoref{sec:CA_bulk_eroder}) removes such a patch in a time $O(d)$. Fluctuations away from a fixed point are therefore typically corrected before further noise accumulates, and the system spends most of its time close to a fixed point of the deterministic CA.
    
    We can make this notion of ``close to a fixed point'' precise by associating each configuration $\sigma$ with a unique fixed point---the one it reaches under the deterministic CA. Under synchronous updates, the CA is not guaranteed to reach a fixed point, since limit cycles can occur. Furthermore, updating the spins asynchronously in two different orders might lead to different fixed points. Therefore, to associate a unique fixed point with each configuration, we use the deterministic CA with a definite order of updates.

    Let $S$ denote a \emph{sweep}: one update of every site, starting at the root and proceeding generation by generation down to the leaves. For any configuration $\sigma$, it is then guaranteed that repeated sweeps converge to a fixed point,
    \begin{equation}
        \overline{\sigma} := S^{\infty}(\sigma), \qquad f_i(\overline{\sigma}) = \overline{\sigma}_i \;\; \forall i.
        \label{eq:sweep_rule}
    \end{equation}
    We refer to $\overline{\sigma}$ as the \emph{subtree configuration} associated with a configuration $\sigma$, and $\overline{\sigma}_i$  as the \emph{subtree state} of site $i$. The value $\overline{\sigma}_i$ can be understood as a coarse-grained representative of the entire subtree rooted at site $i$, so the subtree configuration $\overline{\sigma}$ consists entirely of nested flipped subtrees. The configuration $\sigma$ then consists of the subtree configuration $\overline{\sigma}$ decorated with additional noise.
    Two configurations $\sigma$ and $\sigma'$ are equivalent, written $\sigma \sim \sigma'$, if they are associated with the same fixed point,
    \begin{equation}\label{eq:spin_equiv}
        \sigma \sim \sigma' \iff \overline{\sigma} = \overline{\sigma}',
    \end{equation}
    meaning they have the same subtree configuration with different patterns of noise on top.

    In a fixed point, each site is either aligned or anti-aligned with its parent, in the sense of \autoref{sec:CA_fixed_points}. We say that site $i$ is the \emph{root of a flipped subtree} in the fixed point if it is anti-aligned with its parent. We extend this notion by saying that site $i$ is the root of a flipped subtree in a generic configuration if it has a subtree state which is anti-aligned to the subtree state of its parent spin, that is if
    \begin{equation}
        \overline{\sigma}_i \neq \overline{\sigma}_{\mathsf{pa}(i)}.
    \end{equation}
    In \autoref{sec:CA_subtree_dynamics}, we will see that flipping a subtree state $\overline{\sigma}_i$ requires flipping a number of spins that grows exponentially with the depth of the subtree rooted at $i$, so higher subtrees flip more slowly, undergoing dynamics that are coarse-grained in time.
    
    \subsection{An ultrametric distance between fixed points}\label{sec:hierachy_fp}
    The space of fixed points carries further structure, because the generations of the tree order the sites hierarchically. Label generations so that the leaves are generation $1$ and the root is generation $N_g$, and let $g(i)$ denote the generation of site $i$. We define a distance between two fixed points as the highest generation at which they disagree,
    \begin{equation}
        d(\overline{\sigma},\overline{\sigma}') = \max\{\, g(i) \;:\; \overline{\sigma}_i \neq \overline{\sigma}'_i \,\}, \qquad d(\overline{\sigma},\overline{\sigma}) = 0 .
        \label{eq:ultrametric}
    \end{equation}
    This is an ultrametric distance: it satisfies the strong triangle inequality $d(\overline{\sigma},\overline{\sigma}'') \le \max\{d(\overline{\sigma},\overline{\sigma}'),\, d(\overline{\sigma}',\overline{\sigma}'')\}$, since a disagreement between $\overline{\sigma}$ and $\overline{\sigma}''$ at a site implies a disagreement at that site with $\overline{\sigma}'$ in at least one of the two pairs. Using this notion of distance we can define a hierarchical family of equivalence classes of spin configurations, which generalizes the one introduced in \autoref{eq:spin_equiv}. Specifically, we say that two spin configurations $\sigma$ and $\sigma'$ are $q$-\emph{equivalent} (denoted by $\sim_q$),  if their respective subtree-configurations $\overline{\sigma}$ and $\overline{\sigma}'$ are separated by a distance less than or equal to $q$,
    \begin{equation}
        \sigma \sim_q \sigma' \iff d(\overline{\sigma},\overline{\sigma}') \le q.
        \label{eq:sim_q}
    \end{equation}
    Two configurations are therefore equivalent under $\sim_q$ if their subtree-configurations agree on every site in generations above $q$. For $q=0$ this equivalence relation is identical to \autoref{eq:spin_equiv}. Two configurations are $(N_g-1)$-equivalent when their roots share the same subtree-state value.

    Consider now a transition in which the highest subtree state to flip is at generation $k$. The subtree configurations before and after the transition are therefore at distance exactly $d=k$. This transition connects two configurations that are $q$-inequivalent for every $q<k$, but $q$-equivalent for every $q\geq k$.

    The ultrametric structure found in the space of fixed points of the CA has certain parallels to the spin glass literature, where in particular it appears in the theory of mean-field spin glasses. Below the critical temperature of the Sherrington--Kirkpatrick (SK) model~\cite{PhysRevLett.35.1792}, the Gibbs measure decomposes into many pure states $\alpha$, and M\'ezard~\emph{et al.}~\cite{PhysRevLett.52.1156} showed that the overlaps between them obey $q_{\alpha\gamma} \ge \min\{q_{\alpha\beta}, q_{\beta\gamma}\}$, where
    \begin{equation}
    q_{\alpha\beta} = \frac{1}{N}\sum_{i=1}^{N} m_i^{\alpha}\, m_i^{\beta},
    \end{equation}
    and $m_i^{\alpha} = \langle \sigma_i \rangle_{\alpha}$ is the magnetization of spin $i$ in pure state $\alpha$. Therefore the pure states form a tree of nested clusters. Whereas in the SK model ultrametricity emerges from a disordered Hamiltonian, here it holds by construction, following directly from the tree geometry. Its significance for our model is instead dynamical: as we discuss in \autoref{sec:CA_dynamics_arguments}, the CA dynamics is organized by this hierarchy, with each generation evolving on its own timescale.
    
    \subsection{Subtree-state dynamics and memory failure}\label{sec:CA_subtree_dynamics}
    Sections~\ref{sec:equiv_class} and~\ref{sec:hierachy_fp} associated to every
    configuration $\sigma$ its subtree-configuration $\overline{\sigma}$, and organized these into a hierarchy of equivalence classes $\sim_q$. Under the noisy CA, this association induces an effective dynamics at each level of the hierarchy. This effective dynamics is far more tractable than that of the bare spins: at low noise, spin flips are bulk fluctuations that are eroded rapidly. Therefore only rare, consequential events contribute to the effective dynamics of the system, which we expect (especially at larger $q$) to closely resemble the bare dynamics of the system at all times.

    In this subsection we discuss the elementary processes under which the subtree state of a configuration is able to transition. These are the elementary processes which are responsible for generating the effective dynamics induced at \emph{every} level of the hierarchy of equivalence classes.
    
    The key question is therefore, what causes the subtree state $\overline{\sigma}_i$ to flip as $\sigma$ evolves? As discussed in \autoref{sec:CA_fixed_points}, the fixed points of the CA are configurations of flipped subtrees which themselves contain further flipped subtrees. Therefore naturally, the effective dynamics induced on the subtree-state configurations are those of subtree dynamics. In this picture there are two elementary processes of subtree dynamics, subtrees growing and subtrees shrinking. The conditions under which these processes arise depend on the relative states of the child subtree states.

    In the diagrams that follow, we use a \emph{shield} notation to show how a spin's bare value relates to its subtree state. The color of each node gives its bare spin value $\sigma_i$, and a shield is drawn around the node when it agrees with its subtree state,
    \begin{equation}
    \shieldspin{blue}\,,\ \shieldspin{red} \implies \sigma_i = \overline{\sigma}_i ,
    \end{equation}
    and is left off when they disagree.
    
    \medskip
    \noindent\textbf{Flipped subtrees growing.}
    In this process, several sibling subtrees combine to produce a flipped subtree one generation deeper. Because of the fixed-point structure of the CA, this is the same as the subtree state of a site $i$ flipping from aligned to anti-aligned with its parent, $\overline{\sigma}_i = \overline{\sigma}_{\mathsf{pa}(i)} \to \overline{\sigma}_i \neq \overline{\sigma}_{\mathsf{pa}(i)}$.
    
    Applying \autoref{eq:fp_aligned} to subtree states, let $\alpha$ be the number of children $j \in \mathsf{ch}(i)$ with $\overline{\sigma}_j \neq \overline{\sigma}_{\mathsf{pa}(i)}$. For $\alpha > (K+R)/2$ the CA flips $\sigma_i$ deterministically. For $\alpha = (K+R)/2$, which is possible only when $K+R$ is even, $h_i = 0$, so a single noise event flips $\sigma_i$ and the tie rule keeps it flipped. The subtree state  of site $i$ can therefore flip when at least
    \begin{equation}
        \alpha^* = \left\lceil \frac{K+R}{2} \right\rceil
        \label{eq:alpha_min}
    \end{equation}
    such children are present.

    For $K+R$ odd, consider a configuration with $\alpha < \alpha^*$. Under the noisy CA dynamics, further child subtree states can be flipped. As soon as $\alpha \geq \alpha^*$, the subtree state $\overline{\sigma}_i$ flips, and the bare spin $\sigma_i$ follows deterministically under the CA:
    \begin{equation*}
        \begin{tikzpicture}[
    bnode/.style={circle, draw=black, fill=blue!70!black, minimum size=3.6mm, inner sep=0pt},
    rnode/.style={circle, draw=black, fill=red!70!black,  minimum size=3.6mm, inner sep=0pt},
    every path/.style={line width=1pt},
]
\def\cs{0.5}   % spacing between children
\def\ts{3.0}   % distance between trees
\def\by{-0.52} % y-position of the braces
\def\ai{0.6}   % arrow inset from each tree (larger = shorter arrow)

\newcommand{\grandkids}[1]{
    \foreach \a in {-0.5,-0.17,0.17,0.5} {
        \draw[line width=0.5pt] (#1) -- ++(\a/5,-0.22);
        \draw[line width=0.5pt, dash pattern=on 1.5pt off 1.5pt]
            ($(#1)+(\a/5,-0.22)$) -- ++(\a/5,-0.22);
    }
}
\newcommand{\shield}[2][0.21cm]{
    \draw[shieldcol, line width=1.2pt] (#2) circle (#1);
}

%======================= LEFT TREE (2 red, 3 blue) =======================
\def\x{0}
\node[bnode] (P-root) at (\x,1.8) {};
\node[bnode] (P-mid)  at (\x,1.0) {};
\draw (P-root) -- (P-mid);
\node[rnode] (P-c1) at ({\x-2*\cs},0) {};
\node[rnode] (P-c2) at ({\x-1*\cs},0) {};
\node[bnode] (P-c3) at ({\x+0*\cs},0) {};
\node[bnode] (P-c4) at ({\x+1*\cs},0) {};
\node[bnode] (P-c5) at ({\x+2*\cs},0) {};
\shield{P-root}
\shield{P-mid}
\foreach \i in {1,...,5} {
    \shield{P-c\i}
    \draw (P-mid) -- (P-c\i);
    \grandkids{P-c\i}
}
\draw[decorate,decoration={brace,amplitude=3pt,mirror}]
    ({\x-2.4*\cs},\by) -- ({\x-0.6*\cs},\by)
    node[midway,yshift=-0.4cm] {$\alpha < \alpha^*$};

%======================= ARROW 1 =======================
\draw[->] ({\ai},1.0) -- ({\ts-\ai},1.0)
    node[midway,above=3pt,inner sep=1.5pt] {noise + CA};

%======================= MIDDLE TREE (3 red, 2 blue) =======================
\def\x{\ts}
\node[bnode] (L-root) at (\x,1.8) {};
\node[bnode] (L-mid)  at (\x,1.0) {};
\draw (L-root) -- (L-mid);
\node[rnode] (L-c1) at ({\x-2*\cs},0) {};
\node[rnode] (L-c2) at ({\x-1*\cs},0) {};
\node[rnode] (L-c3) at ({\x+0*\cs},0) {};
\node[bnode] (L-c4) at ({\x+1*\cs},0) {};
\node[bnode] (L-c5) at ({\x+2*\cs},0) {};
\shield{L-root}
% L-mid intentionally NOT shielded (central spin, central panel)
\foreach \i in {1,...,5} {
    \shield{L-c\i}
    \draw (L-mid) -- (L-c\i);
    \grandkids{L-c\i}
}
\draw[decorate,decoration={brace,amplitude=3pt,mirror}]
    ({\x-2.4*\cs},\by) -- ({\x+0.4*\cs},\by)
    node[midway,yshift=-0.4cm] {$\alpha \geq \alpha^*$};

%======================= ARROW 2 =======================
\draw[->] ({\ts+\ai},1.0) -- ({2*\ts-\ai},1.0)
    node[midway,above=3pt,inner sep=1.5pt] {$f(\sigma_i)$};

%======================= RIGHT TREE (3 red, 2 blue) =======================
\def\x{2*\ts}
\node[bnode] (R-root) at ({\x},1.8) {};
\node[rnode] (R-mid)  at ({\x},1.0) {};
\draw (R-root) -- (R-mid);
\node[rnode] (R-c1) at ({\x-2*\cs},0) {};
\node[rnode] (R-c2) at ({\x-1*\cs},0) {};
\node[rnode] (R-c3) at ({\x+0*\cs},0) {};
\node[bnode] (R-c4) at ({\x+1*\cs},0) {};
\node[bnode] (R-c5) at ({\x+2*\cs},0) {};
\shield{R-root}
\shield{R-mid}
\foreach \i in {1,...,5} {
    \shield{R-c\i}
    \draw (R-mid) -- (R-c\i);
    \grandkids{R-c\i}
}
\draw[decorate,decoration={brace,amplitude=3pt,mirror}]
    ({\x-2.4*\cs},\by) -- ({\x+0.4*\cs},\by)
    node[midway,yshift=-0.4cm] {$\alpha \geq \alpha^*$};
\end{tikzpicture}
    \end{equation*}
    The process is recursive. A flipped subtree of depth $k$ can form only after at least $\alpha^*$ of its depth-$(k-1)$ child subtrees have flipped, and each of those needs the same thing from its own children. Growth at any generation therefore comes down to iterating this step from the leaves upwards.
    
    For $K+R$ even, as soon as $\alpha = \alpha^*$ child subtree states are flipped, the local field $h_i(\overline{\sigma})$ vanishes and the subtree state $\overline{\sigma}_i$ follows the bare spin exactly: it can flip when $\sigma_i$ flips due to noise and is not determined by the neighbors alone. Once $\alpha>\alpha^*$ child subtree states are flipped, then $\overline{\sigma}_i$ is determined solely by the subtree states of its neighbors and therefore $\sigma_i$ flips to match it deterministically, and the subtree grows.
    
    \medskip
    \noindent\textbf{Flipped subtrees shrinking.}
    In the second process, a flipped subtree breaks up into several smaller ones. Here the subtree state of a site $i$ flips from anti-aligned to aligned with its parent, $\overline{\sigma}_i \neq \overline{\sigma}_{\mathsf{pa}(i)} \to \overline{\sigma}_i = \overline{\sigma}_{\mathsf{pa}(i)}$. Before this happens, $i$ is the root of a flipped subtree of depth $k$.
    
    Applying \autoref{eq:fp_antialigned} to subtree states, let $\beta$ be the number of children $j \in \mathsf{ch}(i)$ with $\overline{\sigma}_j = \overline{\sigma}_{\mathsf{pa}(i)}$. For $\beta > (K-R)/2$ the CA flips $\sigma_i$ deterministically, while for $\beta = (K-R)/2$, again possible only when $K+R$ is even, a single noise event suffices. The subtree state of site $i$ can therefore flip once at least
    \begin{equation}
        \beta^* = \left\lceil \frac{K-R}{2} \right\rceil
        \label{eq:beta_min}
    \end{equation}
    such children are present.

    For $K+R$ odd, starting from a configuration with $\beta < \beta^*$, noise can flip further child subtree states. As soon as $\beta \geq \beta^*$, the subtree state $\overline{\sigma}_i$ flips, and the bare spin $\sigma_i$ follows deterministically under the CA:
    \begin{equation*}
        \resizebox{\linewidth}{!}{\begin{tikzpicture}[
    bnode/.style={circle, draw=black, fill=blue!70!black, minimum size=3.6mm, inner sep=0pt},
    rnode/.style={circle, draw=black, fill=red!70!black,  minimum size=3.6mm, inner sep=0pt},
    every path/.style={line width=1pt},
]
\def\cs{0.5}   % spacing between children
\def\ts{3.0}   % distance between trees
\def\by{-0.52} % y-position of the braces
\def\ai{0.6}   % arrow inset from each tree (larger = shorter arrow)

\newcommand{\grandkids}[1]{
    \foreach \a in {-0.5,-0.17,0.17,0.5} {
        \draw[line width=0.5pt] (#1) -- ++(\a/5,-0.22);
        \draw[line width=0.5pt, dash pattern=on 1.5pt off 1.5pt]
            ($(#1)+(\a/5,-0.22)$) -- ++(\a/5,-0.22);
    }
}
\newcommand{\shield}[2][0.21cm]{
    \draw[shieldcol, line width=1.2pt] (#2) circle (#1);
}

%======================= LEFT TREE (2 blue, 3 red children) =======================
\def\x{0}
\node[bnode] (P-root) at (\x,1.8) {};
\node[rnode] (P-mid)  at (\x,1.0) {};
\draw (P-root) -- (P-mid);
\node[bnode] (P-c1) at ({\x-2*\cs},0) {};
\node[bnode] (P-c2) at ({\x-1*\cs},0) {};
\node[rnode] (P-c3) at ({\x+0*\cs},0) {};
\node[rnode] (P-c4) at ({\x+1*\cs},0) {};
\node[rnode] (P-c5) at ({\x+2*\cs},0) {};
\shield{P-root}
\shield{P-mid}
\foreach \i in {1,...,5} {
    \shield{P-c\i}
    \draw (P-mid) -- (P-c\i);
    \grandkids{P-c\i}
}
\draw[decorate,decoration={brace,amplitude=3pt,mirror}]
    ({\x-2.4*\cs},\by) -- ({\x-0.6*\cs},\by)
    node[midway,yshift=-0.4cm] {$\beta < \beta^*$};

%======================= ARROW 1 =======================
\draw[->] ({\ai},1.0) -- ({\ts-\ai},1.0)
    node[midway,above=5pt,inner sep=1.5pt] {noise + CA};

%======================= MIDDLE TREE (3 blue, 2 red children) =======================
\def\x{\ts}
\node[bnode] (L-root) at (\x,1.8) {};
\node[rnode] (L-mid)  at (\x,1.0) {};
\draw (L-root) -- (L-mid);
\node[bnode] (L-c1) at ({\x-2*\cs},0) {};
\node[bnode] (L-c2) at ({\x-1*\cs},0) {};
\node[bnode] (L-c3) at ({\x+0*\cs},0) {};
\node[rnode] (L-c4) at ({\x+1*\cs},0) {};
\node[rnode] (L-c5) at ({\x+2*\cs},0) {};
\shield{L-root}
% L-mid intentionally NOT shielded (central spin, central panel)
\foreach \i in {1,...,5} {
    \shield{L-c\i}
    \draw (L-mid) -- (L-c\i);
    \grandkids{L-c\i}
}
\draw[decorate,decoration={brace,amplitude=3pt,mirror}]
    ({\x-2.4*\cs},\by) -- ({\x+0.4*\cs},\by)
    node[midway,yshift=-0.4cm] {$\beta \geq \beta^*$};

%======================= ARROW 2 =======================
\draw[->] ({\ts+\ai},1.0) -- ({2*\ts-\ai},1.0)
    node[midway,above=5pt,inner sep=1.5pt] {$f(\sigma_i)$};

%======================= RIGHT TREE (3 blue, 2 red children) =======================
\def\x{2*\ts}
\node[bnode] (R-root) at ({\x},1.8) {};
\node[bnode] (R-mid)  at ({\x},1.0) {};
\draw (R-root) -- (R-mid);
\node[bnode] (R-c1) at ({\x-2*\cs},0) {};
\node[bnode] (R-c2) at ({\x-1*\cs},0) {};
\node[bnode] (R-c3) at ({\x+0*\cs},0) {};
\node[rnode] (R-c4) at ({\x+1*\cs},0) {};
\node[rnode] (R-c5) at ({\x+2*\cs},0) {};
\shield{R-root}
\shield{R-mid}
\foreach \i in {1,...,5} {
    \shield{R-c\i}
    \draw (R-mid) -- (R-c\i);
    \grandkids{R-c\i}
}
\draw[decorate,decoration={brace,amplitude=3pt,mirror}]
    ({\x-2.4*\cs},\by) -- ({\x+0.4*\cs},\by)
    node[midway,yshift=-0.4cm] {$\beta \geq \beta^*$};
\end{tikzpicture}}
    \end{equation*}
    The depth-$k$ flipped subtree rooted at $i$ is then gone. The $K - \beta$ children that still disagree with $\overline{\sigma}_{\mathsf{pa}(i)}$ each remain the root of a flipped subtree of depth $k-1$.

    For $K+R$ even, as soon as $\beta = \beta^*$ child subtree states are flipped, the local field $h_i(\overline{\sigma})$ vanishes and the subtree state $\overline{\sigma}_i$ follows the bare spin exactly. Once $\beta>\beta^*$ child subtree states are flipped, then $\overline{\sigma}_i$ is determined solely by the subtree states of its neighbors and therefore $\sigma_i$ flips to match it deterministically, and the subtree shrinks.

    \medskip  
    \noindent\textbf{Memory time.}
    Subtree states also give a natural definition of memory loss. Initialize the system at $t = 0$ in the all-$(+1)$ state. The tree retains its memory at time $t$ if freezing the configuration and running the deterministic sweep $S$ until convergence returns the root to $+1$. Noise-induced flips of the bare root spin are corrected in this way, so they do not count as memory loss. This test is exactly what the subtree state measures, since $\overline{\sigma}(t) = S^\infty\big(\sigma(t)\big)$. We therefore define the memory time as
    \begin{equation}
        t^* = \inf\left\{ t > 0 \,:\, \overline{\sigma}_{\mathrm{root}}(t) \neq \overline{\sigma}_{\mathrm{root}}(0) \right\},
    \end{equation}
    which depends only on the subtree state of the root. However, this is determined by the configuration of the full tree through the sweep $S$. Memory is therefore stored collectively across every generation, rather than in the root spin alone.

    Memory failure can then be understood as a process of subtrees growing all the way up to the root of the tree. The root has no parent, so its subtree state flips once at least half of its $K+1$ children have $\overline{\sigma}_j = -1$, that is, once at least $\lceil (K+1)/2 \rceil$ flipped subtrees of depth $N_g - 1$ are present. Each of these in turn needs at least $\alpha^*$ flipped subtrees of depth $N_g - 2$, and so on down to the leaves.

    Together, the growing and shrinking processes describe the full dynamics of the subtree states on the tree. They also link the dynamics at one level of the hierarchy of equivalence classes (\autoref{eq:sim_q}) to the dynamics at the next level down. In the next section, we make this link quantitative with a self-consistent model of the subtree-state dynamics.

    \section{A self-consistent model for the subtree-state dynamics}
    \label{sec:CA_dynamics_arguments}

    In this section we build a self-consistent model of the subtree-state dynamics. The model rests on a single assumption: the subtree states at successive generations of the tree evolve on strongly separated timescales. In other words, the hierarchy of equivalence classes $\sim_q$ is matched by a hierarchy of timescales. This assumption makes the subtree-state dynamics analytically tractable, and allows us to make predictions for both the steady state and the memory time.
    
    Specifically, the separation of timescales allows sibling subtree states to be treated as independent, conditioned on their shared parent, which allows us to derive a closed recursion relating the subtree-state dynamics at generation $k$ to those at generation $k-1$. This analysis in turn predicts that under this assumption our CA has a nontrivial steady state and a stretched-exponential memory time,
    \begin{equation}
        \tau_{\mathrm{mem}} \sim \exp\!\left(a N_s^{b}\right), \qquad b = \log_K R .
    \end{equation}
    For $R > 1$, the recursion reproduces the separation of timescales it assumes, so the assumption is recovered self-consistently. For $R = 1$ it does not, and the argument breaks down. This is consistent with the polynomial bound on memory times for Glauber dynamics on the tree~\cite{Martinelli_2004, Berger2005}.
    We numerically verify many of these predictions in \autoref{sec:numerics}.
    
    In \autoref{sec:separation-of-timescales} and \autoref{sec:CA_transition_pathways}, we restrict our discussion to $K+R$ odd, for which the local field of a bulk site never vanishes. This is for readability: for $K+R$ even, sites with zero local field introduce additional details into the subtree-state dynamics, but as we outline in \appref{app:even}, once those details are taken into account the dynamics obey the same self-consistent model for suitably modified subtree states. 
    The rest of our analysis depends only on the thresholds $\alpha^*$ and $\beta^*$, and therefore holds for either parity of $K+R$.

    \subsection{The separation of timescales}\label{sec:separation-of-timescales}

    Here we make precise the central assumption of our self-consistent model: a strong separation of timescales between the subtree-state dynamics at successive generations. To define these timescales, we first introduce the \emph{alignment variables}
    \begin{equation}
        \overline{s}_i := \overline{\sigma}_i\, \overline{\sigma}_{\mathsf{pa}(i)} \in \{\pm 1\},
        \label{eq:domain_wall_def}
    \end{equation}
    which are analogous to coarse-grained domain-wall variables. These indicate whether site $i$ is aligned ($+1$) or anti-aligned ($-1$) with its parent. That is, at subtree-state level, whether a domain wall separates the two. The timescales we are interested in are those on which these variables change sign, either through errors ($+1 \to -1$) or recoveries ($-1 \to +1$). 
    
    For $K+R$ even, a site can have zero local field, in which case its subtree state follows its bare spin, and $\overline{s}_i$ is switched back and forth rapidly by noise. These fast switches do not reflect the slow subtree-state dynamics that we are interested in. In \appref{app:even} we show how to remove them, and that the resulting effective dynamics reduce to those described below for $K+R$ odd. 
    
    For a generation-$k$ site $i$, let $\mathcal{T}^{\pm}_i(t)$ be the total time up to $t$ during which $\overline{s}_i = \pm 1$, and let $\mathcal{N}^{\pm}_i(t)$ be the number of times $\overline{s}_i$ changes sign from $\pm 1$ over the same period. We define the error and recovery rates of generation $k$ as
    \begin{equation}
        \tilde{\epsilon}_k := \lim_{t \to \infty} \frac{\mathcal{N}^{+}_i(t)}{\mathcal{T}^{+}_i(t)}, \qquad
        \tilde{r}_k := \lim_{t \to \infty} \frac{\mathcal{N}^{-}_i(t)}{\mathcal{T}^{-}_i(t)},
        \label{eq:rate_def}
    \end{equation}
    so that $\tilde{\epsilon}_k^{-1}$ and $\tilde{r}_k^{-1}$ are the mean durations of aligned and anti-aligned periods of a generation-$k$ site, respectively. By symmetry they depend only on $k$, since all sites in a generation are equivalent. Since the CA is a majority vote, each spin tends to agree with its neighbors, and in particular with its parent. Subtree states therefore spend longer aligned with their parent than anti-aligned, i.e. $\tilde{\epsilon}_k < \tilde{r}_k$.
    
    With these definitions, the separation of timescales assumption can be written as three inequalities:
    \begin{gather}
        \tilde{\epsilon}_{k} \gg \tilde{\epsilon}_{k+1}, \qquad \tilde{r}_{k} \gg \tilde{r}_{k+1}, \qquad \tilde{r}_{k} \gg \tilde{\epsilon}_{k+1}.
        \label{eq:timescale_ansatz}
    \end{gather}
    The first two conditions state that both errors and recoveries become much rarer further up the tree. That is, a subtree state remains aligned with its parent for much longer than its children remain aligned with it, and likewise remains anti-aligned for much longer. The third condition states that recoveries at generation $k$ occur at a much higher rate than errors at generation $k+1$. In other words, a subtree state typically remains aligned with its parent for much longer than its children remain anti-aligned with it.
    
    From the definition of the alignment variables in \autoref{eq:domain_wall_def}, $\overline{s}_i$ can change sign in two ways: either $\overline{\sigma}_i$ flips, or $\overline{\sigma}_{\mathsf{pa}(i)}$ flips. We can therefore split each of the rates in \autoref{eq:rate_def} into contributions from these two processes,
    \begin{equation}
       \tilde{\epsilon}_k =  \epsilon_k  + \epsilon_k^{(\mathrm{pa})}, \qquad
        \tilde{r}_k = r_k + r_k^{(\mathrm{pa})},
        \label{eq:rate_split}
    \end{equation}
    where $\epsilon_k$ and $r_k$ are the rates at which $\overline{\sigma}_i$ itself flips while it is aligned and anti-aligned with $\overline{\sigma}_{\mathsf{pa}(i)}$, respectively. Similarly, $\epsilon_k^{(\mathrm{pa})}$ and $r_k^{(\mathrm{pa})}$ are the rates at which the parent's subtree state $\overline{\sigma}_{\mathsf{pa}(i)}$ flips while site $i$ is aligned and anti-aligned with it, respectively.
    
    Combined with these definitions, the separation of timescales assumption has several consequences for the subtree-state dynamics. We now discuss the three that are central to our analysis.

    \medskip
    \noindent\textbf{(i) The parent can be treated as fixed on relevant timescales.} The parent's subtree state very rarely changes during a typical aligned or anti-aligned period of $i$, so sign changes of $\overline{s}_i$ are overwhelmingly caused by $\overline{\sigma}_i$ itself flipping. This can be shown by bounding the parent contributions to the rates in \autoref{eq:rate_split}. In \appref{app:parent_fixed} we show that 
    \begin{equation}\label{eq:parent_bound}
        \frac{\epsilon_k^{(\mathrm{pa})}}{\tilde{\epsilon}_k},\ \frac{r_k^{(\mathrm{pa})}}{\tilde{r}_k}
        \;\leq\; 2\tilde{\epsilon}_{k+1}\left(\frac{1}{\tilde{\epsilon}_k} + \frac{1}{\tilde{r}_k}\right) \ll 1,
    \end{equation}
    where the final inequality follows directly from the separation of timescales assumption in \autoref{eq:timescale_ansatz}. Hence $\tilde{\epsilon}_k \simeq \epsilon_k$ and $\tilde{r}_k \simeq r_k$, the rates at which $\overline{\sigma}_i$ itself flips. Equivalently, since $\epsilon_k^{(\mathrm{pa})}/\tilde{\epsilon}_k$ and $r_k^{(\mathrm{pa})}/\tilde{r}_k$ are the probabilities that an aligned or anti-aligned period of $i$ is ended by its parent flipping, the parent's subtree state almost never changes within a single such period. When analyzing the subtree-state dynamics at generation $k$, we may therefore treat $\overline{\sigma}_{\mathsf{pa}(i)}$ as fixed. 
    
    The separation of timescales also carries over directly to the rates at which subtree states themselves flip. Since $\tilde{\epsilon}_k \simeq \epsilon_k$ and $\tilde{r}_k \simeq r_k$ at every generation, we have that 
    \begin{equation}\label{eq:timescale_ansatz_self}
        \epsilon_k \gg \epsilon_{k+1}, \qquad r_k \gg r_{k+1}, \qquad r_k \gg \epsilon_{k+1}.
    \end{equation}
    In what follows, we therefore work directly with $\epsilon_k$ and $r_k$.
    
    \medskip
    \medskip
    \noindent\textbf{(ii) Child subtrees rapidly reach a steady state after their parent flips.} By (i), when analyzing a site $i$ at generation $k$ we may treat $\overline{\sigma}_{\mathsf{pa}(i)}$ as fixed. The alignment $\overline{s}_i$ then changes only when $\overline{\sigma}_i$ flips, switching from aligned to anti-aligned at rate $\epsilon_k$ and back at rate $r_k$. Its dynamics can therefore be approximated by a two-state Markov process, with steady state
    \begin{equation}
    \label{eq:rhok_}
        \rho_k := \Pr\bigl(\overline{s}_i = -1\bigr) \simeq \frac{\epsilon_k}{\epsilon_k + r_k}, \qquad g(i) = k.
    \end{equation}
    Deviations from this steady state decay exponentially at rate $\epsilon_k + r_k$. The children of $i$, at generation $k-1$, therefore relax on a timescale
    \begin{equation}
        (\epsilon_{k-1} + r_{k-1})^{-1} \leq r_{k-1}^{-1} \ll \epsilon_k^{-1},\ r_k^{-1},
        \label{eq:child_relaxation}
    \end{equation}
    where the final inequality follows from \autoref{eq:timescale_ansatz_self}. The right-hand side gives the time $\overline{\sigma}_i$ typically remains in its new state after flipping: $\epsilon_k^{-1}$ if it is aligned with its own parent, and $r_k^{-1}$ if it is anti-aligned. After each flip of $\overline{\sigma}_i$, the child subtrees therefore rapidly reach a steady state, conditioned on the new value of $\overline{\sigma}_i$, and remain in it until $\overline{\sigma}_i$ next flips.
    
    Since $\tilde{\epsilon}_k \simeq \epsilon_k$ and $\tilde{r}_k \simeq r_k$, the expectation $\tilde{\epsilon}_k < \tilde{r}_k$ gives $\rho_k < 1/2$. In fact, as we show in \autoref{sec:self_consistency}, $\epsilon_k \ll r_k$, so that $\rho_k \simeq \epsilon_k / r_k \ll 1$. In the steady state, subtree states are therefore almost always aligned with their parent.

    \medskip
    \noindent\textbf{(iii) Siblings can be treated as independent.} This follows from (i) and (ii). With $\overline{\sigma}_i$ fixed, the subtrees rooted at the children of $i$ are disjoint, and each evolves according to its own configuration and the value of $\overline{\sigma}_i$ alone. Any correlations between siblings are therefore inherited from their shared history. For example, when $\overline{\sigma}_i$ flips, every child that was aligned with its old value becomes anti-aligned at the same moment. By (ii), each child subtree relaxes to its steady state long before $\overline{\sigma}_i$ next flips, so these correlations are lost. Conditioned on $\overline{\sigma}_i$, sibling subtree states can therefore be treated as independent, and their joint steady state is a product of identical single-subtree distributions.
    \medskip
    
    Together, these consequences make the subtree-state dynamics far more tractable. In the remainder of this section, we use them to predict the steady state and memory time of the tree, and show that for $R > 1$ the separation of timescales is recovered self-consistently. We begin by examining the mechanism by which a subtree state transitions between aligned and anti-aligned with its parent, and what the separation of timescales implies for the rate at which this occurs.

    \subsection{Transition pathways and bottlenecks}\label{sec:CA_transition_pathways}

    Subtree-configurations are fixed points of the CA. Combining the fixed-point conditions of \autoref{sec:CA_fixed_points} with the separation of timescales, we now describe the pathway by which a generation-$k$ subtree state flips. This will allow the rates $\epsilon_k$ and $r_k$ to be related to the analogous rates at generation $k-1$ in \autoref{sec:CA_timescales}.
    
    A consequence of the fixed-point conditions [\autoref{eq:fp_aligned} and \autoref{eq:fp_antialigned}] is that a subtree state aligned with its parent has fewer than $\alpha^*$ children anti-aligned with it, and a subtree state anti-aligned with its parent has fewer than $\beta^*$ children anti-aligned with it, with $\alpha^*$ and $\beta^*$ given in \autoref{eq:alpha_min} and \autoref{eq:beta_min}.

    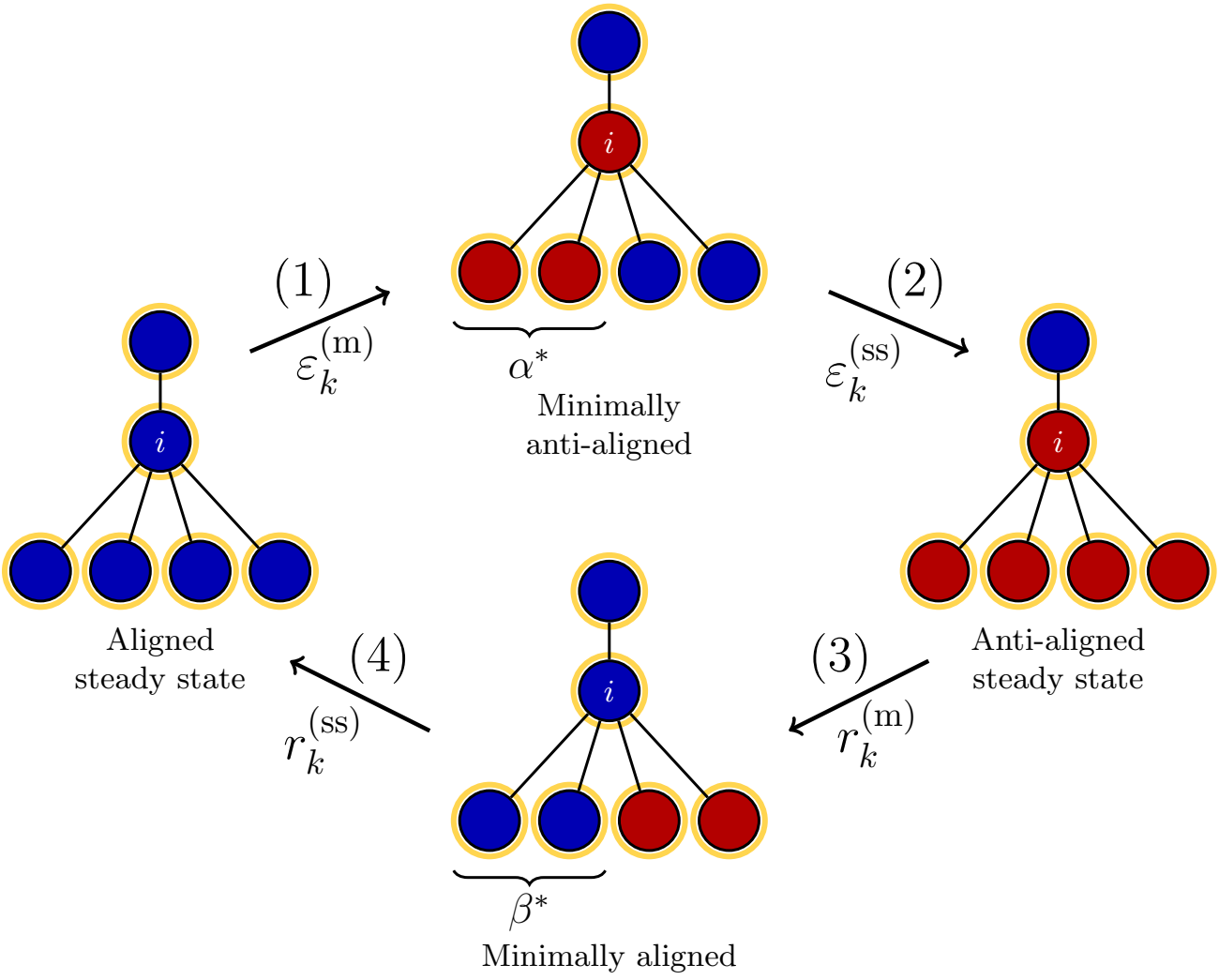
\begin{figure}
        \centering
        \resizebox{\linewidth}{!}{\begin{tikzpicture}[every path/.style={thick}]

% ---- helper: shield ring around a node (scaled from the 13mm/0.78cm version) ----
\newcommand{\smallshield}[1]{%
    \draw[shieldcol, line width=1.6pt] (#1) circle (0.36cm);
}

% ---- helper: draw one mini-tree (root - mid - 4 leaves) ----
% #1 name prefix, #2 center x, #3 center y (of the mid node region),
% #4 mid-node color, #5-#8 the 4 leaf colors (left to right)
\newcommand{\minitree}[8]{%
    \node[circle,draw=black,fill=blue!70!black,minimum size=6mm,inner sep=0pt] (#1-root) at (#2,#3+1.3) {};
    \node[circle,draw=black,fill=#4,minimum size=6mm,inner sep=0pt,text=white] (#1-mid) at (#2,#3+0.3) {$i$};
    \node[circle,draw=black,fill=#5,minimum size=6mm,inner sep=0pt] (#1-l1) at (#2-1.2,#3-1.0) {};
    \node[circle,draw=black,fill=#6,minimum size=6mm,inner sep=0pt] (#1-l2) at (#2-0.4,#3-1.0) {};
    \node[circle,draw=black,fill=#7,minimum size=6mm,inner sep=0pt] (#1-l3) at (#2+0.4,#3-1.0) {};
    \node[circle,draw=black,fill=#8,minimum size=6mm,inner sep=0pt] (#1-l4) at (#2+1.2,#3-1.0) {};
    \smallshield{#1-root}
    \smallshield{#1-mid}
    \smallshield{#1-l1}
    \smallshield{#1-l2}
    \smallshield{#1-l3}
    \smallshield{#1-l4}
    \draw (#1-root) -- (#1-mid);
    \draw (#1-mid) -- (#1-l1);
    \draw (#1-mid) -- (#1-l2);
    \draw (#1-mid) -- (#1-l3);
    \draw (#1-mid) -- (#1-l4);
}

% ---- diamond layout ----
% LEFT: all blue
\minitree{L}{-4.5}{0}{blue!70!black}{blue!70!black}{blue!70!black}{blue!70!black}{blue!70!black}
\node at (-4.5,-1.9) {\shortstack{Aligned\\steady state}};

% TOP: mixed
\minitree{T}{0}{3.0}{red!70!black}{red!70!black}{red!70!black}{blue!70!black}{blue!70!black}
\draw[decorate,decoration={brace,amplitude=4pt,mirror}]
    (-1.56,1.5) -- (-0.04,1.5)
    node[midway,yshift=-0.42cm] {\large $\alpha^*$};
\node at (0,0.45) {\shortstack{Minimally\\anti-aligned}};

% RIGHT: all red
\minitree{R}{4.5}{0}{red!70!black}{red!70!black}{red!70!black}{red!70!black}{red!70!black}
\node at (4.5,-1.9) {\shortstack{Anti-aligned\\steady state}};

% BOTTOM: mixed
\minitree{B}{0}{-2.5}{blue!70!black}{blue!70!black}{blue!70!black}{red!70!black}{red!70!black}
\draw[decorate,decoration={brace,amplitude=4pt,mirror}]
    (-1.56,-4.0) -- (-0.04,-4.0)
    node[midway,yshift=-0.42cm] {\large $\beta^*$};
\node at (0,-4.88) {Minimally aligned};

% ---- connecting arrows ----
% Labels are centred on the midpoint of each arrow and offset perpendicular
% to it by \lblsep: process number on the outer side, rate on the inner side.
\def\lblsep{0.42cm}

% (1) aligned steady state -> minimally anti-aligned
\coordinate (a1) at (-3.6,1.2); \coordinate (b1) at (-2.2,1.8);
\draw[->,very thick] (a1) -- (b1);
\coordinate (m1) at ($(a1)!0.5!(b1)$);
\node at ($(m1)!\lblsep!90:(b1)$)  {\Large $(1)$};
\node at ($(m1)!\lblsep!-90:(b1)$) {\Large $\varepsilon_k^{(\mathrm{m})}$};

% (2) minimally anti-aligned -> anti-aligned steady state
\coordinate (a2) at (2.2,1.8); \coordinate (b2) at (3.6,1.2);
\draw[->,very thick] (a2) -- (b2);
\coordinate (m2) at ($(a2)!0.5!(b2)$);
\node at ($(m2)!\lblsep!90:(b2)$)  {\Large $(2)$};
\node[xshift=-5pt, yshift=-2pt] at ($(m2)!\lblsep!-90:(b2)$) {\Large $\varepsilon_k^{(\mathrm{ss})}$};

% (3) anti-aligned steady state -> minimally aligned
\coordinate (a3) at (3.2,-1.9); \coordinate (b3) at (1.8,-2.6);
\draw[->,very thick] (a3) -- (b3);
\coordinate (m3) at ($(a3)!0.5!(b3)$);
\node at ($(m3)!\lblsep!-90:(b3)$) {\Large $(3)$};
\node at ($(m3)!\lblsep!90:(b3)$)  {\Large $r_k^{(\mathrm{m})}$};

% (4) minimally aligned -> aligned steady state
\coordinate (a4) at (-1.8,-2.6); \coordinate (b4) at (-3.2,-1.9);
\draw[->,very thick] (a4) -- (b4);
\coordinate (m4) at ($(a4)!0.5!(b4)$);
\node at ($(m4)!\lblsep!-90:(b4)$) {\Large $(4)$};
\node[xshift=-5pt, yshift=-2pt] at ($(m4)!\lblsep!90:(b4)$)  {\Large $r_k^{(\mathrm{ss})}$};

\end{tikzpicture}}
        \caption{The mechanism under which a generation $k$ subtree-state transitions from aligned to anti-aligned and vice versa. 
        }
    \label{fig:transition_pathways}
    \end{figure}

    The separation of timescales and its three consequences give a simple picture of how a subtree state flips, shown in \autoref{fig:transition_pathways}. Consider a generation-$k$ site $i$ whose subtree state is aligned with its parent, which we treat as fixed by consequence (i). By (ii) and (iii), its children are independent and in their steady state, each anti-aligned with $i$ with probability $\rho_{k-1} \ll 1$ (\autoref{eq:rhok_}). The expected number of anti-aligned children, $K\rho_{k-1}$, is therefore much smaller than $\alpha^*$. Eventually, however, a rare fluctuation leaves $\alpha^*$ of them simultaneously anti-aligned, and $\overline{\sigma}_i$ flips. Immediately afterwards, $i$ is anti-aligned with its parent and agrees only with the $\alpha^*$ children that triggered the flip. We call this configuration \emph{minimally anti-aligned}. It is itself a fixed point, since the remaining $K-\alpha^* < \beta^*$ children are too few to flip $i$ back. We denote the rate of reaching it, process (1), by $\epsilon_k^{(\mathrm{m})}$. The remaining $K-\alpha^*$ children, now anti-aligned with $i$, then recover, and the subtree relaxes to its anti-aligned steady state, as given in \autoref{eq:rhok_}. We denote the rate of this second process, (2), by $\epsilon_k^{(\mathrm{ss})}$.

    By the separation of timescales, the second process is fast. The remaining children recover on a timescale $(\epsilon_k^{(\mathrm{ss})})^{-1} \sim (\epsilon_{k-1} + r_{k-1})^{-1}$, which by \autoref{eq:child_relaxation} is much shorter than the typical time $(\epsilon_k^{(\mathrm{m})})^{-1}$ needed to reach the minimally anti-aligned configuration. That is, $\epsilon_k^{(\mathrm{ss})} \gg \epsilon_k^{(\mathrm{m})}$, so the transition is limited by process (1), and $\epsilon_k \simeq \epsilon_k^{(\mathrm{m})}$.\footnote{Child errors during process (2) can occasionally reverse the flip, but this changes $\epsilon_k$ and $r_k$ only by $O(1)$ factors.}

    The reverse process is analogous. Starting from the anti-aligned steady state, $\overline{\sigma}_i$ flips back once $\beta^*$ children are simultaneously anti-aligned with $i$. This gives a \emph{minimally aligned} configuration, in which $i$ agrees only with the $\beta^*$ children that triggered the flip. We denote the rate of this process, (3), by $r_k^{(\mathrm{m})}$. This configuration is again a fixed point, since the remaining $K-\beta^* < \alpha^*$ children are too few to flip $i$ back. These children, now anti-aligned with $i$, then recover, and the subtree relaxes to its aligned steady state at rate $r_k^{(\mathrm{ss})}$, process (4). As before, $(r_k^{(\mathrm{ss})})^{-1} \sim (\epsilon_{k-1}+r_{k-1})^{-1}$ is much shorter than $(r_k^{(\mathrm{m})})^{-1}$, so the recovery is limited by process (3), and $r_k \simeq r_k^{(\mathrm{m})}$. In summary, the transition rates of a generation-$k$ subtree state are set by the rates at which the minimal configurations are reached from the steady states,
    \begin{equation}
        \epsilon_k \simeq \epsilon_k^{(\mathrm{m})}, \qquad r_k \simeq r_k^{(\mathrm{m})}, \qquad \epsilon_k^{(\mathrm{ss})} \sim r_k^{(\mathrm{ss})} \sim \epsilon_{k-1} + r_{k-1}.
    \end{equation}
    To find $\epsilon_k$ and $r_k$, we therefore need only the rates at which $\alpha^*$ or $\beta^*$ children are simultaneously anti-aligned with $i$. Since child subtrees rapidly reach their steady state and can be treated as independent, these rates can be related directly to those at generation $k-1$, as we now discuss.

    \subsection{Dependence of rates on generation}\label{sec:CA_timescales}
    
    With the transition pathways established, we can now relate the error and recovery rates at generation $k$ to those at generation $k-1$. The key quantity is the steady-state probability that a generation-$k$ subtree state is anti-aligned with its parent, given in \autoref{eq:rhok_},
    \begin{equation}\label{eq:dw_density}
        \rho_k = \Pr\bigl(\overline{\sigma}_i \neq \overline{\sigma}_{\mathsf{pa}(i)}\bigr) \simeq \frac{\epsilon_k}{\epsilon_k + r_k}, \qquad g(i) = k.
    \end{equation}
    We refer to $\rho_k$ as the \emph{coarse-grained domain-wall density}, since it gives the density of domain walls between subtree states at generation $k$.
    
    As shown in \autoref{sec:CA_transition_pathways} for $K+R$ odd, and in \appref{app:even} for $K+R$ even, errors (recoveries) at generation $k$ are limited by the rate at which $\alpha^*$ ($\beta^*$) of the children are \emph{simultaneously} anti-aligned. By consequences (ii) and (iii), the child subtree states are in their steady state and independent, so each is anti-aligned with probability $\rho_{k-1}$, independently of the others.

    Each generation-$k$ rate is an attempt frequency, set by generation $k-1$, multiplied by a success probability. A generation-$(k-1)$ child, treated as a two-state system, loses memory of its state on its relaxation timescale $(\epsilon_{k-1} + r_{k-1})^{-1}$, so the children of a generation-$k$ site are effectively resampled at a frequency $\epsilon_{k-1} + r_{k-1}$. Since the children are independent and each is anti-aligned with probability $\rho_{k-1}$, each resampling yields $m$ simultaneously anti-aligned children with probability $\sim \rho_{k-1}^{m}$. An error requires $m = \alpha^*$, so that
    \begin{equation}\label{eq:creation_scaling}
        \epsilon_k \sim (\epsilon_{k-1} + r_{k-1})\, \rho_{k-1}^{\alpha^*},
    \end{equation}
    and similarly, since a recovery requires $m = \beta^*$,
    \begin{equation}\label{eq:destruction_scaling}
        r_k \sim (\epsilon_{k-1} + r_{k-1})\, \rho_{k-1}^{\beta^*}.
    \end{equation}
    Here and below, $\sim$ denotes equality up to factors bounded above and below by constants depending only on $K$ and $R$. Such factors include combinatorial prefactors and powers of $1-\rho_{k-1}$, which are $O(1)$ since $\rho_{k-1} < 1/2$. From the expression for the coarse-grained domain wall density, given in \autoref{eq:rhok_}, we have
    \begin{equation}\label{eq:occupation_rec_1} 
    \rho_{k} \sim \frac{\bigl(\rho_{k-1}\bigr)^{\alpha^*-\beta^*}}{1+\bigl(\rho_{k-1}\bigr)^{\alpha^*-\beta^*}} = \frac{\bigl(\rho_{k-1}\bigr)^{R}}{1+\bigl(\rho_{k-1}\bigr)^{R}} \sim \bigl(\rho_{k-1}\bigr)^{R},
    \end{equation}
    where we have used that $\alpha^* -\beta^* = R$. Defining $u_k = -\ln\rho_k$, \autoref{eq:occupation_rec_1} becomes
    \begin{equation}
        u_k = R\,u_{k-1} + c_k, \qquad c_k = O(1),
    \end{equation}
    where $c_k$ collects all $O(1)$ prefactors that have been neglected. Iterating down to some generation $k_0$ gives
    \begin{equation}
        u_k = R^{k-k_0}\Bigl[u_{k_0} + \sum_{j=k_0+1}^{k} R^{-(j-k_0)} c_j\Bigr].
    \end{equation}
    Since the $c_j$ are bounded, i.e. $|c_j| \leq c$, where $c$ is some $O(1)$ constant, the sum converges as $k\to\infty$ for $R>1$ and is bounded in magnitude by $c/(R-1)$. We can therefore write 
    \begin{equation}\label{eq:recursion_asymptotic}
        \ln\rho_k \simeq R^{k-k_0}\ln\tilde\rho_{k_0}, \qquad \text{i.e.} \qquad \rho_k \sim \tilde\rho_{k_0}^{\,R^{k-k_0}},
    \end{equation}
    where we have defined the effective domain-wall density at generation $k_0$,
    \begin{equation}\label{eq:rho_tilde_k_0}
        \tilde\rho_{k_0} = \rho_{k_0}\exp\Bigl(-\sum_{j > k_0} R^{-(j-k_0)}\, c_j\Bigr).
    \end{equation}
    Provided $\rho_{k_0}$ is sufficiently small, such that $\tilde\rho_{k_0} < 1$, $\rho_k$ decays double-exponentially in $k$ for $k>k_0$. 
    
    The existence of such a $k_0$, however, lies outside the scope of this self-consistency argument. Nevertheless, for a depth-3 subtree whose parent spin is held fixed, in the low-$T$ limit, $\rho_3$ can be computed exactly (when $K+R$ is odd). We discuss this result, and what it implies for the existence of a suitable $k_0$, in \autoref{sec:k_nucleation}.

    For $R=1$, by contrast, the same substitution gives $u_k = u_{k-1} + c_k$, so the $O(1)$ corrections $c_k$ are no longer suppressed from one generation to the next, but accumulate. Successive domain-wall densities then differ by at most a bounded factor, so that $\rho_k$ decays at most exponentially in $k$. This is parametrically slower than the double-exponential decay found for $R>1$ (assuming there exists a generation $k_0$ such that  $\tilde{\rho}_{k_0}<1$).

    \subsection{Checking self-consistency}\label{sec:self_consistency}
    
    We have shown that, for $R>1$, a strong separation of timescales together with the existence of a generation $k_0$ at which $\tilde{\rho}_{k_0}<1$ implies that $\rho_k$ decays double-exponentially with $k$. We now check whether this result in turn recovers the separation of timescales from which it was derived.
    
    In this case, $\rho_k \sim \tilde\rho_{k_0}^{\,R^{k-k_0}}$ for $k\geq k_0$. Substituting this into \autoref{eq:creation_scaling} and \autoref{eq:destruction_scaling}, and using \autoref{eq:rhok_},  $\epsilon_{k-1}+r_{k-1} = \epsilon_{k-1}/\rho_{k-1} = r_{k-1}/(1-\rho_{k-1})$, gives, for $k>k_0$,
    \begin{align}
        \frac{\epsilon_{k}}{\epsilon_{k-1}} &\sim \rho_{k-1}^{\alpha^*-1} \sim \tilde\rho_{k_0}^{\,(\alpha^*-1) R^{k-1-k_0}}, \label{eq:ratio_eps}\\
        \frac{r_{k}}{r_{k-1}} &\sim \rho_{k-1}^{\beta^*} \sim \tilde\rho_{k_0}^{\,\beta^* R^{k-1-k_0}}, \label{eq:ratio_r}\\
        \frac{\epsilon_{k}}{r_{k-1}} &\sim \rho_{k-1}^{\alpha^*} \sim \tilde\rho_{k_0}^{\,\alpha^* R^{k-1-k_0}}. \label{eq:ratio_eps_r}
    \end{align} 
    Since $\alpha^* \geq 2$ and $\beta^* \geq 1$, all three exponents are positive, and for $R>1$ they grow exponentially with $k$. Since $\tilde\rho_{k_0} < 1$, each ratio therefore vanishes double-exponentially, so that $\epsilon_k \ll \epsilon_{k-1}$, $r_k \ll r_{k-1}$ and $\epsilon_k \ll r_{k-1}$ for sufficiently large $k$. The separation of timescales in \autoref{eq:timescale_ansatz_self} is thus recovered self-consistently. Further, the separation of timescales becomes an increasingly better approximation further from the leaves. 
    
    The same recursions also confirm that $\epsilon_k \ll r_k$, as anticipated in \autoref{sec:separation-of-timescales}. Dividing \autoref{eq:creation_scaling} by \autoref{eq:destruction_scaling} gives
    \begin{equation}
        \frac{\epsilon_k}{r_k} \sim \rho_{k-1}^{\alpha^*-\beta^*} = \rho_{k-1}^{R} \sim \tilde\rho_{k_0}^{\,R^{k-k_0}},
    \end{equation}
    which likewise vanishes double-exponentially. Sufficiently far from the leaves, subtree states are therefore almost always aligned with their parent, with $\rho_k \simeq \epsilon_k/r_k \ll 1$.

    For $R=1$, by contrast, the separation of timescales is not recovered. Since $\rho_k\sim\rho_{k-1}$, the recursion no longer suppresses the domain-wall density from one generation to the next. Nothing then guarantees that $\rho_{k-1}\ll 1$, so the ratios in \autoref{eq:ratio_eps}--\autoref{eq:ratio_eps_r}, which are powers of $\rho_{k-1}$, need not be small. The analysis is therefore not self-consistent for $R=1$, and makes no predictions in this case.

    \subsection{Initial conditions for the recursion}
    \label{sec:k_nucleation}
    Below $k_0$, close to the leaves, the separation of timescales does not need to hold. Here, the recursion for $\rho_k$ does not apply, and successive generations can evolve on comparable timescales. These generations form a boundary layer whose thickness is set by the local dynamics near the leaves.

    Whether such a generation exists lies outside the scope of the recursion, which only propagates $\rho_k$ upwards from a given starting generation. However, we can gain insight into this question by computing $\rho_2$ and $\rho_3$ exactly for subtrees of depth two and three whose parent spin is held fixed, in line with consequence~(i). Within the subtree, no separation of timescales is assumed.

    As derived in \appref{app:nucleation_calculation}, in the low-$T$ limit with asynchronous updates,
    \begin{equation}
        \rho_2 = \frac{K+1-\alpha^*}{2(K+1)-\tilde{K}+\delta_{K-R,1}\,K(K+1)/2},
        \label{eq:rho2}
    \end{equation}
    where $\tilde{K}=K+1$ for $K+R$ odd and $\tilde{K}=K$ for $K+R$ even.  For $K+R$ odd,\footnote{For $K+R$ odd, the local field of every bulk site is odd and hence never zero, so ties never occur. Each number of anti-aligned children then corresponds to a single family of fixed points, which greatly simplifies the allowed transitions (see \appref{app:nucleation_calculation}).}
    \begin{equation}
        \frac{\rho_3}{1-\rho_3} = x_2^{R}\,\frac{P_{\beta^*}(x_2)}{P_{\alpha^*}(x_2)}, \qquad P_n(x) = \sum_{c=0}^{n-1}\binom{K}{c}x^{c},
        \label{eq:rho3}
    \end{equation}
    where $x_2 = \rho_2/(1-\rho_2)$. We do not give the corresponding expression for $K+R$ even, but expect $\rho_3$ to take similar values. Since $\beta^*<\alpha^*$, the ratio of polynomials in \autoref{eq:rho3} is less than one, so that $\rho_3<x_2^{R}$: the exact dynamics near the leaves suppresses domain walls at least as strongly as the recursion would predict. Evaluating \autoref{eq:rho3} for several values of $K$ and $R$ gives
    \begin{center}
    \setlength{\tabcolsep}{14pt}
    \begin{tabular}{cccc}
    \hline\hline
    $K$ & $R$ & $\rho_2$ & $\rho_3$ \\
    \hline
    3 & 2 & $1/10$ & $8.9\times10^{-3}$ \\
    4 & 3 & $1/15$ & $2.8\times10^{-4}$ \\
    5 & 2 & $1/3$  & $1.1\times10^{-1}$ \\
    5 & 4 & $1/21$ & $4.9\times10^{-6}$ \\
    6 & 3 & $2/7$  & $2.8\times10^{-2}$ \\
    6 & 5 & $1/28$ & $5.6\times10^{-8}$ \\
    \hline\hline
    \end{tabular}
    \end{center}
    In every case $\rho_3$ is small.  Since $\tilde{\rho}_3$ differs from $\rho_3$ only by an $O(1)$ factor, this suggests that $\tilde{\rho}_3<1$, so that $k_0=3$ is possible for these systems. Provided the separation of timescales holds for $k>3$, our model self-consistently predicts that $\rho_k$ then decays double-exponentially in $(k-k_0)$.
    
    Although restricted to $K+R$ odd, this calculation suggests that a finite $k_0$ exists generically at low $T$. In this limit, every transition between fixed points consists of a single noise event followed by a deterministic relaxation, so all rates are proportional to $T$, and $\rho_2$ and $\rho_3$ are set purely by combinatorial factors depending on $K$ and $R$.

    We now turn to the predictions of the self-consistent model (assuming a finite $k_0$ exists), first for the memory time and then for the steady state.

    \subsection{Memory time predictions}\label{sec:memory_time_predictions}
    As discussed in \autoref{sec:CA_subtree_dynamics}, memory failure occurs when the subtree state of the root, $\overline{\sigma}_{\text{root}}$, changes from its initial value. The memory time is therefore set by the rate at which the root subtree state flips, $\tau_\text{mem}\sim\epsilon_{N_g}^{-1}$. Since the root has no parent, this requires only $\gamma^*=\lceil (K+1)/2\rceil$ of its child subtree states to be anti-aligned with it. Following \autoref{eq:creation_scaling}, and using $\epsilon_{N_g-1}+r_{N_g-1}\sim r_{N_g-1}$, we have
    \begin{equation}\label{eq:eps_Ng}
        \epsilon_{N_g} \sim r_{N_g-1}\,\rho_{N_g-1}^{\gamma^*} \sim r_{N_g-1}\,\tilde{\rho}_{k_0}^{\,\gamma^* R^{N_g-1-k_0}}.
    \end{equation}
    By \autoref{eq:destruction_scaling}, the attempt frequency $r_{N_g-1}$ is itself suppressed in the same way, so that to leading order $\ln\epsilon_{N_g}\propto R^{N_g}\ln\tilde\rho_{k_0}$. Since the number of spins scales as $N_s\sim K^{N_g}$, we have $R^{N_g}\sim N_s^{b}$ with $b=\log_K R$, and therefore
    \begin{equation}\label{eq:exp_mem}
        \tau_\text{mem} \sim \exp\!\left(a\, N_s^{b}\right),
    \end{equation}
    for some $a>0$. The self-consistent separation of timescales thus implies a memory time that is stretched-exponential in the number of spins.
    
    While we have defined the memory time via the subtree state of the root with polarized initial conditions, the analysis in this section tells us that other fixed points can have long lifetimes, and the tree can store information in nodes other than the root. If the system starts in a generic fixed point, then the subtree states at generation $k$ will only begin to flip on timescales double-exponential in $k$. In the discussion we connect these slow timescales to the ultrametric structure of the fixed points.
    
    \subsection{Steady-state predictions}\label{sec:steady_state_predictions}
    On timescales short compared with $\tau_{\text{mem}}$, the root subtree state is fixed, and the rest of the tree relaxes to a steady state conditioned on it. We now ask what our analysis predicts for this steady state, focusing on two properties: the magnetization and the correlation functions.

    Our analysis concerns subtree states, whereas these observables are defined in terms of bare spins. At low $T$, however, the two rarely differ. A disagreement $\sigma_i\neq\overline{\sigma}_i$ is created by a noise event and removed by the deterministic dynamics within a time $O(1)$, so each spin disagrees with its subtree state with probability $O(T)$. Predictions for subtree states therefore give the leading, $O(T^0)$, term of the corresponding bare-spin expectation values.

    \medskip
    \noindent\textbf{Magnetization.}
    We define the coarse-grained magnetization at generation $k$ as the expectation value of the subtree state of a site $i$ in that generation,
    \begin{equation}
        \overline{M}_k = \langle \overline{\sigma}_i \rangle, \qquad g(i) = k,
    \end{equation}
    which is independent of the choice of $i$ since all sites in a generation are equivalent. For a spin $i$ in generation $k$, the subtree state is the product of alignment variables along the path connecting $i$ to the root,
    \begin{equation}
        \overline{\sigma}_i = \overline{\sigma}_{\text{root}}\prod_{j \in \Gamma_i} \overline{s}_j,
    \end{equation}
    where $\Gamma_i$ denotes $i$ and its ancestors below the root, one in each generation $m = k, \dots, N_g-1$. For $k\geq k_0$, we can treat each $\overline{s}_l$ as independent, which follows from the separation of timescales assumption. As a result, the coarse-grained magnetization factorizes as
    \begin{equation}
    \begin{split}
        \overline{M}_k &= \Bigl\langle \overline{\sigma}_{\text{root}} \prod_{l \in \Gamma_i} \overline{s}_l \Bigr\rangle
        \simeq \bigl\langle \overline{\sigma}_{\text{root}} \bigr\rangle \prod_{m=k}^{N_g-1} (1- 2\rho_m) \\
        &\simeq 1- 2\rho_k + O(\rho_k^R) \simeq 1 - 2\tilde{\rho}_{k_0}^{\,R^{k-k_0}},
    \end{split} \label{eqn:mag_expect}
    \end{equation}
    where in the second line we have conditioned on the root being in the $+1$ subtree state, $\langle \overline{\sigma}_{\text{root}} \rangle = 1$. For $k<k_0$, the separation of timescales does not apply, and the $\overline{s}_l$ below generation $k_0$ are not necessarily independent. Let $i$ be a site at generation $k$, and $i'$ its ancestor at generation $k_0$. Splitting $\Gamma_i$ at generation $k_0$ then gives
    \begin{equation}\label{eqn:mag_below_k0}
        \overline{M}_k = \Bigl\langle \prod_{\substack{l\in\Gamma_i\\ g(l)<k_0}} \overline{s}_l \Bigr\rangle\, \overline{M}_{k_0} = C_k\,\overline{M}_{k_0},
    \end{equation}
    where $C_k=\langle\overline{\sigma}_i\overline{\sigma}_{i'}\rangle$ is an $O(1)$ constant, set by the dynamics of the generations between $i$ and $i'$. As $k$ approaches $k_0$, we expect $C_k$ to increase monotonically.
    
    At low $T$, the bare magnetization therefore satisfies $M_k=\langle\sigma_i\rangle=\overline{M}_k+O(T)$. We thus expect a nonzero, generation-dependent magnetization, which increases further from the leaves.
    
    \medskip
    \noindent\textbf{Two-point correlations.}
    A similar calculation gives the two-point correlation functions. Consider two sites $i$ and $j$ with closest common ancestor $a$, and let $\Gamma_{ij}$ denote the sites on the paths from $i$ and $j$ up to, but excluding, $a$. Since $\overline{\sigma}_a^2=1$, the product of their subtree states is
    \begin{equation}
        \overline{\sigma}_i \overline{\sigma}_j = \prod_{l \in \Gamma_{ij}} \overline{s}_l .
    \end{equation}
    Provided $g(a)>k_0$, an analogous calculation to that for the magnetization gives
    \begin{equation}\label{eqn:correl_expec}
        \langle \overline{\sigma}_i \overline{\sigma}_j \rangle
        = \frac{\overline{M}_{g(i)}\,\overline{M}_{g(j)}}{\overline{M}_{g(a)}^{\,2}}
        \simeq \overline{M}_{g(i)}\,\overline{M}_{g(j)},
    \end{equation}
    where the final step uses $\overline{M}_{g(a)}\simeq1$. For $g(a)\leq k_0$, both sites lie within the boundary layer below a single generation-$k_0$ site, and $\langle \overline{\sigma}_i \overline{\sigma}_j \rangle$ is instead an $O(1)$ constant set by the dynamics of the lowest generations. Since distant sites always have $g(a)>k_0$, the correlation remains nonzero however far apart $i$ and $j$ are. As for the magnetization, $\langle\sigma_i\sigma_j\rangle=\langle\overline{\sigma}_i\overline{\sigma}_j\rangle+O(T)$ at low $T$.

    The model therefore predicts a steady state with long-range order and a nonzero, generation-dependent magnetization. These predictions are numerically tested in \autoref{sec:steady_state_numerics}.
    
    \subsection{The breakdown of the self-consistent model}\label{sec:model_breakdown}
    Our analysis is self-consistent for $R>1$, provided a suitable $k_0$ exists, but it rests on a low-$T$ picture and must break down above some critical noise rate $T_c$. There are two natural ways in which this can occur, according to whether order is lost in the bulk or from the boundary.

    In the first, the bulk itself disorders: flipped domains are created in the bulk faster than the bulk eroder property of \autoref{sec:CA_bulk_eroder} can remove them. Configurations then no longer remain close to fixed points, and the assumptions underlying the subtree-state picture cease to hold. This mechanism does not involve the boundary, and is analogous to the order--disorder transition of the majority vote CA on random graphs, which are locally tree-like but have no boundary~\cite{Pereira2005}.

    In the second, the bulk would remain ordered, but errors generated near the leaves can no longer be confined there. In our analysis, the generations below $k_0$ form a boundary layer in which $\rho_k$ is $O(1)$. This mechanism corresponds to the depth $k_0$ of this layer diverging as $T\to T_c$, so that order is lost from the leaves inward, as for the Ising model on the tree. This is precisely the mechanism that the nonreciprocal rule is designed to suppress.

    Our low-$T$ analysis cannot determine which of these mechanisms sets $T_c$. In \autoref{sec:steady_state} we study this transition numerically, and discuss this question further.

    \section{Numerical results}
    \label{sec:numerics}
    
    One consequence of the self-consistency argument is the existence of a nontrivial steady-state phase, in which magnetization increases towards the root. In this section we numerically investigate this phase, as well as the critical properties of the phase transition of the CA. Specifically we are able to perform scaling collapses which produce critical exponents which are consistent with those of Ising mean field theory.

    \subsection{The nontrivial steady state}\label{sec:steady_state_numerics}

    \label{sec:NESS}
    \begin{figure}[htbp]
        \centering
        \includegraphics[width=1.0\linewidth]{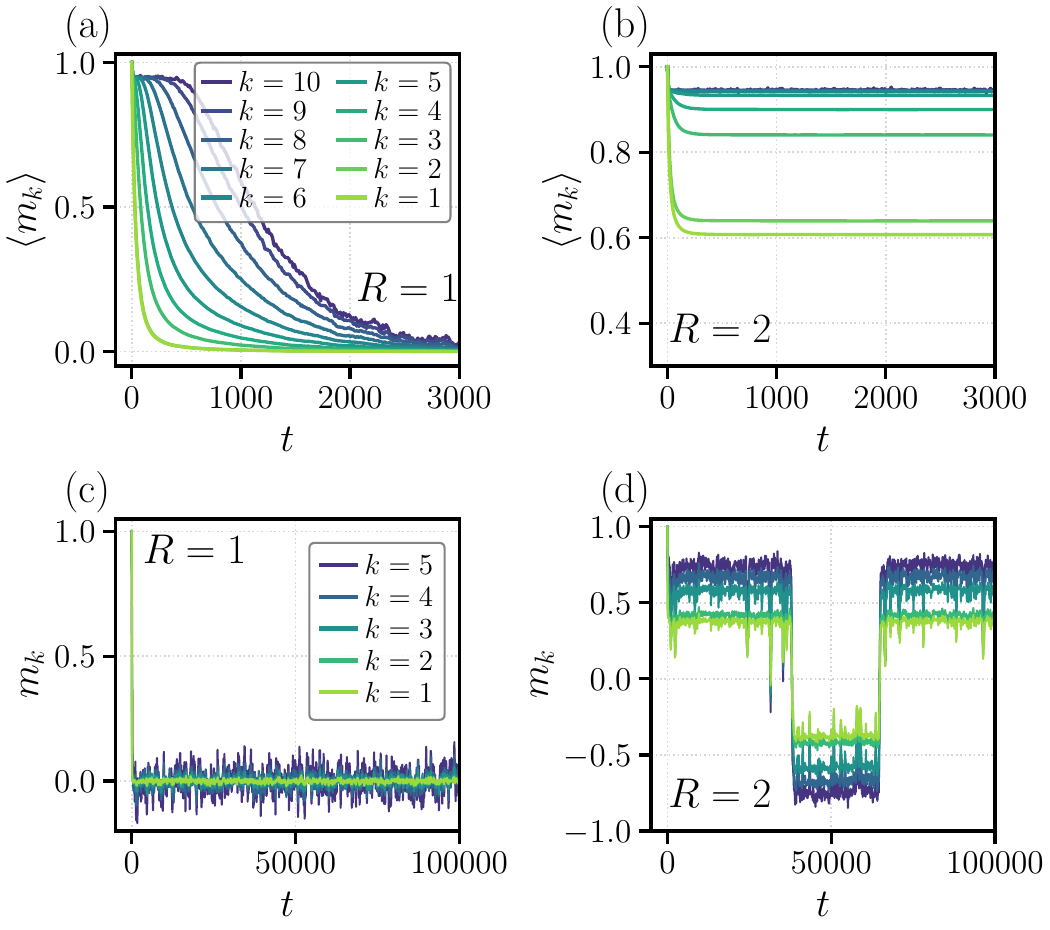}
        \caption{Generation-resolved magnetization dynamics for $K=3$, starting from the uniform $+1$ state. Average magnetization $\langle m_k \rangle$ at early times for $R=1$ (a) and $R=2$ (b), with $T=0.05$ and $N_g=10$. Single realizations of the late-time dynamics for $R=1$ (c) and $R=2$ (d), with $T=0.1$ and $N_g=11$.}
        \label{fig:gen_resolved_time}
    \end{figure}

    We first investigate the behavior of the magnetization $\langle m_k\rangle$ resolved by generation $k$ averaged over many realizations of the dynamics, starting from a uniform initial state.
    As previously discussed, under reciprocal dynamics ($R=1$), a tree exhibits only a trivial disordered steady state. Although the memory time at the root is polynomial in $N_s$, the leaves rapidly approach $\langle m_1\rangle =0$. Intermediate generations' magnetizations decay at intermediate timescales. The result is a dynamical state that is continuously approaching the trivial $m=0$ steady state. This is illustrated in  \autoref{fig:gen_resolved_time}(a), where we plot the time-dependent magnetization averaged over 7500 runs.
    
    This is in contrast to what is predicted by the self-consistent argument of \autoref{sec:CA_dynamics_arguments} for $R>1$. There, we expect the system to  reach a steady state with generation-dependent but time-independent magnetization.  This is shown, for $R=2$, in \autoref{fig:gen_resolved_time}(b), with data averaged over 23000 runs. We see that the system approaches a steady state with a nonzero average magnetization, which increases as you move up the tree, up to some constant value set by the noise floor. Also note that the magnetization near the root seems to converge at a value close to 0.95. This is as expected as the noise rate $T = 0.05$, and hence the noise floor is approximately $0.95$ (to leading order).

    It is also instructive to consider what happens at much longer timescales. For $R=1$, each typical realization of the dynamics decays to the trivial $m=0$ state and stays there for all time (shown in \autoref{fig:gen_resolved_time}(c) for a representative sample). For $R>1$, the magnetization averaged over realizations also decays to $\langle m \rangle = 0$ (over much longer timescales), but this hides the behavior of individual realizations.  
    In each individual run, the system sits at a steady state with $m>0$ for time $\tau_\text{mem} \sim \exp(aN_s^b)$, and then spontaneously flips to a steady state with $m<0$ due to large-scale fluctuations in the system via the mechanism described in \autoref{sec:CA_dynamics_arguments} (shown in \autoref{fig:gen_resolved_time}(d) for a representative sample). Because these flips happen stochastically, the ensemble average magnetization reaches $\langle m \rangle = 0$, but no individual run reaches the trivial $m=0$ steady state. This is the dynamical statement of spontaneous symmetry breaking, and is also visible in the nonzero value of the order parameter $\langle m^2 \rangle$.

    \begin{figure}
        \centering
       
        \includegraphics[width=1.0\linewidth]{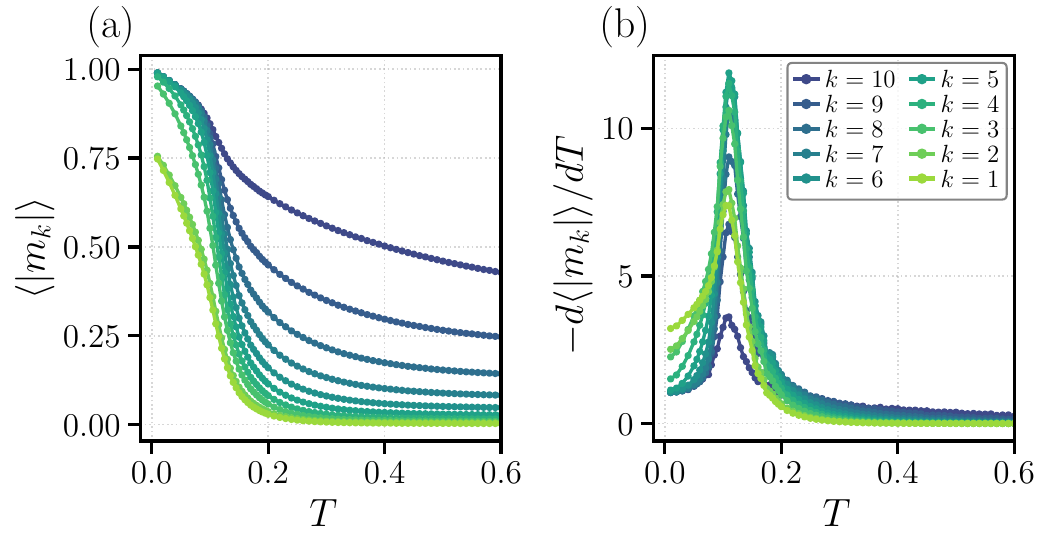}
       \caption{Generation-resolved steady-state magnetization $\langle|m_k|\rangle$ (a) and its rate of change with noise, $-d\langle|m_k|\rangle/dT$ (b), as a function of noise (temperature) $T$ for the nonreciprocal majority CA with $K=3$, $R=2$, and $N_g=11$. Note that $-d\langle|m_k|\rangle/dT$ reaches its maximum at approximately the same value of $T$ for each generation. }
        \label{fig:gen_resolved_transition}
    \end{figure}
    
    We can ask how the nature of the steady state changes as a function of the noise rate $T$. Because the steady state magnetization changes from positive to negative on numerically accessible timescales [\autoref{fig:gen_resolved_time}(d)], we show the time-average of the absolute value of the late-time magnetization as a function of generation $k$ and noise rate $T$ in \autoref{fig:gen_resolved_transition}(a). At small $T$, all generations have nonzero magnetization. As $T$ increases, $\langle |m| \rangle$ continuously approaches 0 for generations close to the leaves. The absolute magnetization at generations closer to the root does not vanish immediately, but that is due to fluctuations in $m_k$ that all contribute positively to $\langle |m| \rangle$. This behavior is suggestive of a phase transition.
    
    To see the phase transition more clearly, we plot the derivative 
    $-\frac{d\langle |m| \rangle}{dT}$
    in \autoref{fig:gen_resolved_transition}(b). All generations have their fastest change in magnetization at the same value, near $T\simeq 0.13$. This provides further evidence that the phase transition happens in all generations at the same value of $T$. We will see in \autoref{sec:steady_state} that this is indeed a sharp phase transition, via finite-size scaling.

    The data in \autoref{fig:gen_resolved_transition} are obtained from between 99 and 857 runs. Here a sweep is one time step of the CA, during which each site is updated once on average under asynchronous updates. Each run begins with 5000 equilibration sweeps, during which the system relaxes from its initial state to the steady state and no data is recorded, followed by 10,000 measurement sweeps, in which the magnetization is recorded once per sweep. For all steady-state properties shown in this figure and the ones below, the data are averaged over all measurement sweeps and over all independent runs.

\begin{figure}
        \centering
        
        \includegraphics[width=1.0\linewidth]{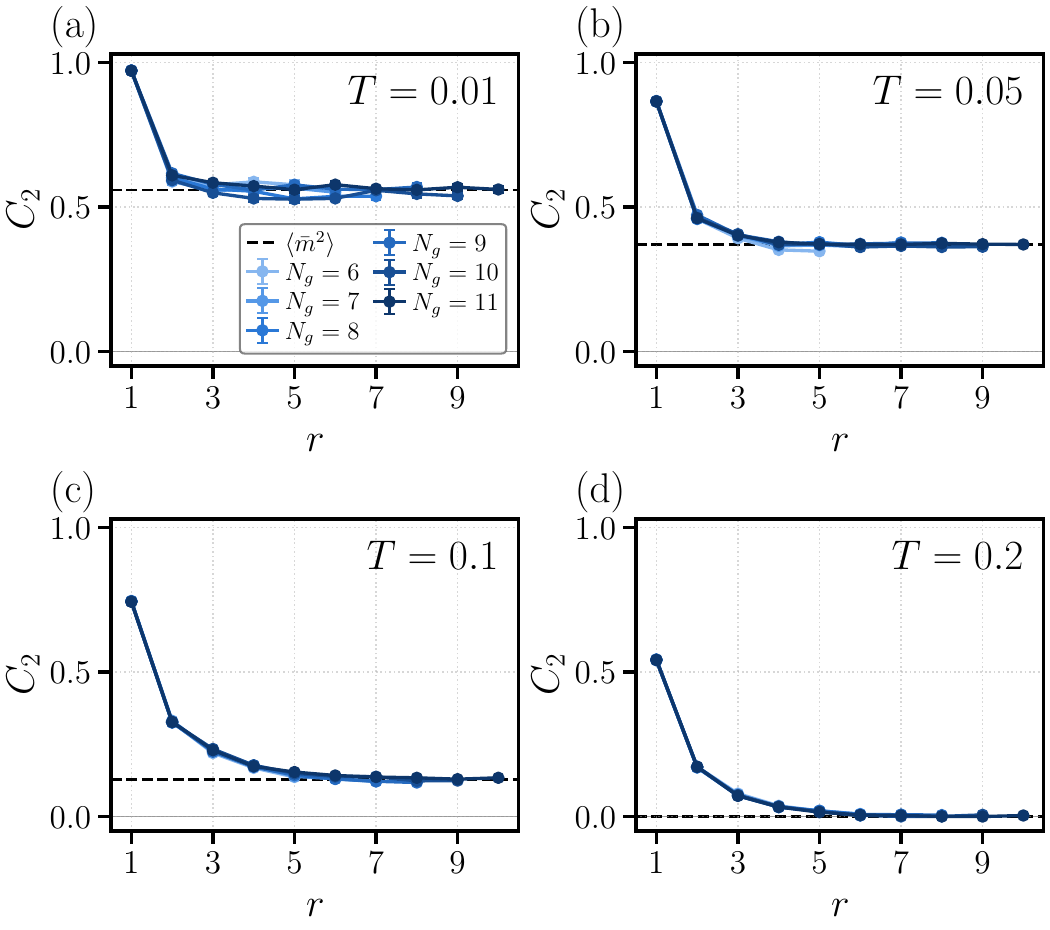}

       \caption{Steady-state leaf--leaf correlator $C_2 = \langle \sigma_i \sigma_j \rangle$
      for a tree with $K = 3$, $R = 2$, 
      as a function of the number of generations $r$ separating the two leaves $i$ and $j$ from their nearest common ancestor. Panels (a)--(d) show $T = 0.01$, $0.05$, $0.1$ and $0.2$, respectively. Colors denote the number of generations $N_g = 6$--$11$, and dashed lines represent the values of $\langle |m_1| \rangle^2$ from \autoref{fig:gen_resolved_transition}.
      }
        \label{fig:leaf_correlation}
    \end{figure}

    Two-point correlation functions also provide evidence of LRO. \autoref{eqn:correl_expec} already predicts that correlation functions will depend on the generation of each spin, so it does not make sense to look naively at how correlations depend on the graph distance between spins. Instead, it is better to look at correlations between spins at a fixed generation and vary the distance between them. In \autoref{fig:leaf_correlation} we choose that generation to be the leaf spins in order to have the most statistics, and plot
    \begin{equation}
    C_2(r) = \frac{1}{P(r)} \sum_{|i-j|=2r} \langle \sigma_i\sigma_j\rangle ,
    \end{equation}
    where $|i-j|$ is the graph distance between two leaf spins $\sigma_i$ and $\sigma_j$ and 
    \begin{equation}
    P(r) = \begin{cases} (K^2-1)\,K^{N_g+r-3}, & r\le N_g-2,\\[2pt]
    (K+1)\,K^{2N_g-3}, & r = N_g-1,\end{cases}
    \end{equation}
    is the number of pairs at separation $2r$.
    In other words, $C_2(r)$ is the correlation of two leaf spins that share an ancestor $r$ generations above them. Data are obtained from 48–90 independent runs, each consisting of 5000 equilibration sweeps followed by 10,000 measurement sweeps. In each measurement  we choose a single pair of leaf spins $i$ and $j$ at separation $2r$ and measure $\sigma_i\sigma_j$, then average over sweeps to estimate $C_2(r)$.
    
    For large separation, the correlations approach
    \begin{equation}
    C_2 \simeq \langle m_1^2 \rangle,
    \end{equation}
    signifying LRO.
    Note that the correlations reach a nonzero plateau only for small $T$. In \autoref{fig:leaf_correlation} we also include, as dashed horizontal lines, the values $\langle |m_1| \rangle^2$ from \autoref{fig:gen_resolved_transition}, which show excellent agreement with the plateaus.  The variance $\langle m_1^2 \rangle - \langle |m_1| \rangle^2$ is small except at the critical point (see \autoref{fig:stationary_collapses}).

\begin{figure}
        \centering
        \includegraphics[width=0.8\linewidth]{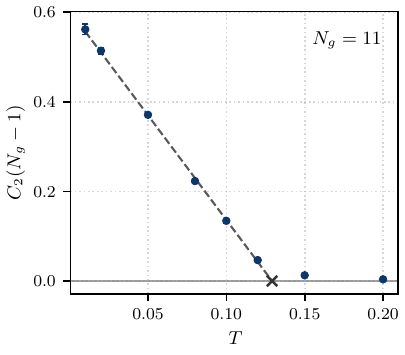}

       \caption{ Extracting the critical noise rate from the plateau of the correlation function, $C_2(N_g-1)$. For $T<T_c$, the plateau is strikingly linear in $T-T_c$. A linear fit gives $T_c = 0.129(1)$.}
        \label{fig:leaf_leaf_correl_T_dependence}
    \end{figure}

    On a tree with $N_g$ generations, the most distant leaf spins have $r=N_g-1$.
    We plot the value $C_2(N_g-1)$ as a function of $T$ in \autoref{fig:leaf_leaf_correl_T_dependence}, which shows a monotonic decay to 0. The plateaus are strikingly linear in $T-T_c$, allowing us to extract a critical noise strength by a linear fit. This fit gives $T_c = 0.129(1)$.
    
    These observations suggest the existence of a  phase transition. In the next subsection we explore this transition through finite-size scaling of the whole-tree magnetization $\langle m \rangle$ and its variance, and see that the transition is indeed sharp.

    \subsection{Critical properties of the steady state}\label{sec:steady_state}
    
    \begin{figure*}
        \centering
        \includegraphics[width=1.0\textwidth]{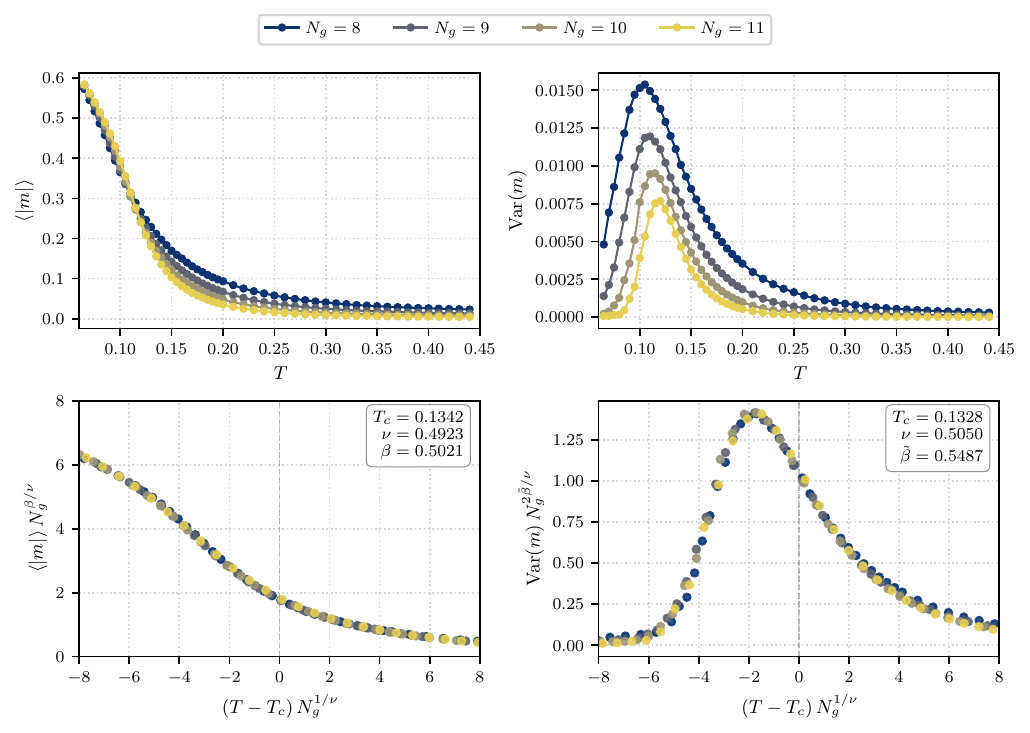}
        \caption{Finite-size scaling collapses of the magnetization and 
        variance for the nonreciprocal majority vote CA with $K=3$, $R=2$. The extracted critical exponents are close to $\beta = \tilde \beta = 1/2$ and $\nu = 1/2$. 
        }
        \label{fig:stationary_collapses}
    \end{figure*}
    
    We now characterize the steady-state phase transition quantitatively via finite-size scaling of the average magnetization $\langle |m| \rangle$, as well as its variance $\mathrm{Var}(m) = \langle m^2\rangle - \langle |m|\rangle^2$,  where
    \begin{equation}
        m = \frac{1}{N_s}\sum_i \sigma_i
    \end{equation}
    is the average magnetization across the whole tree. For small $T$, the stationary distribution spontaneously breaks the Ising symmetry and is characterized by a finite magnetization. As $T$ increases, the system undergoes a continuous transition to a disordered phase in which the stationary distribution is symmetric and the average magnetization vanishes.
    
    The steady-state value of $\langle |m| \rangle$ as a function of temperature for several system sizes is shown in the top-left panel of \autoref{fig:stationary_collapses}. 
    The data show that $\langle |m| \rangle$ decays from nonzero at low $T$ to near zero at larger $T$,  and that $\mathrm{Var}(m)$, shown in the top-right panel, exhibits a peak near the critical temperature. We extract $T_c$ more precisely via finite-size scaling collapse of both quantities, as shown in the bottom row of \autoref{fig:stationary_collapses}. Data are obtained from 20–1572 independent runs, each consisting of 5000 equilibration sweeps followed by 10,000-100,000 measurement sweeps, with measurements taken once per sweep.

    We collapse the data using the scaling ansatz
    \begin{align}
    \langle |m| \rangle &= N_g^{-\beta / \nu} \Phi \left [ (T-T_c) N_g^{1/\nu} \right],\\
    \mathrm{Var}(m) &= N_g^{- 2\tilde\beta / \nu} \Psi \left[ (T-T_c) N_g^{1/\nu} \right],
    \end{align}
    where $\Phi(x)$ and $\Psi(x)$ are two universal functions that control the scaling. Note that the system size enters through the number of generations $N_g$, not the total number of spins $N_s \sim K^{N_g}$. The exponent $\nu$ therefore characterizes a critical lengthscale measured in graph distance. Whereas $\mathrm{Var} (m)$ would scale as $N_g^{\gamma/\nu-d}$ in equilibrium, the nonequilibrium dynamics break the relationship between correlation and response, so the variance is not necessarily proportional to the susceptibility. Furthermore, the assumption of a single lengthscale in the distribution of $m$ would predict $\beta=\tilde\beta$, but analyzing finite-size scaling for both variables allows us to test this relationship and the existence of a single scaling parameter.
    
    The collapses are shown in the bottom two panels of \autoref{fig:stationary_collapses}. From the collapse of $\langle |m| \rangle$ we find $T_c = 0.134 \pm 0.002$, $\nu = 0.49 \pm 0.01$, and $\beta = 0.50 \pm 0.01$, where the uncertainty is one standard error, estimated via a jackknife resampling over the system sizes $N_g=8,\ldots,11$, omitting one size at a time.
    From $\mathrm{Var}(m)$ we obtain $T_c = 0.133 \pm 0.004$, $\nu = 0.51 \pm 0.01$, and $\tilde\beta = 0.55 \pm 0.03$. 
    In all cases, the exponents are close to $\beta = 1/2$ and $\nu = 1/2$, and $\beta$ and $\tilde \beta$ agree within their combined uncertainty ($1.6\sigma$). Furthermore, the critical temperature $T_c \approx 0.13$ extracted from the steady-state observables is in good agreement with both the value from the correlation functions in \autoref{sec:steady_state_numerics} and the value extracted from the memory time data in \autoref{sec:memory_time}, providing a consistency check on the analyses.
    
    We can also compare our exponents with those found in equilibrium. Continuous ferromagnetic transitions in generic systems with local Ising-symmetric dynamics are expected to belong to the equilibrium Ising universality class~\cite{Grinstein1985}. Numerical studies of the asynchronous Toom rule find critical exponents close to those of the 2d Ising model~\cite{Ray2024}. 
    However, the equilibrium Ising model on the Cayley tree has no LRO with open boundary conditions, so there is no phase transition to compare to directly.
    
    The closest equilibrium analogues are the ferromagnetic transition on the Bethe lattice, which has no leaves, or Bethe-Peierls transition on the Cayley tree with polarized boundary conditions~\cite{Eggarter1974, Matsuda1974}. At the Bethe-Peierls transition the critical exponent is known to be  $\beta=1/2$~\cite{Moraal1978}. The ferromagnetic transition on the Bethe lattice also has $\beta=1/2$~\cite{Baxter}, but a correlation length exponent $\nu=1$ when the length is extracted after factoring out the exponential geometric decay of the connected correlation function~\cite{Hu1998}. In contrast, our finite-size scaling analysis gives $\nu\approx 1/2$, so the criticality in our model is different from these equilibrium analogues.
    
    The phase transitions also differ in more detailed ways. In the Bethe-Peierls transition, because the leaf spins are fixed, the magnetization decays from the leaves inward. In our setup, the leaves are the least protected from noise, and therefore the magnetization increases towards the root [\autoref{fig:gen_resolved_transition}(a)].

    As discussed in \autoref{sec:model_breakdown}, the self-consistent model for the dynamics can break down either in the bulk, when the bulk eroder property fails to remove flipped domains, or from the boundary, when the depth $k_0$ of the boundary layer diverges. The difference between our measured exponent $\nu\approx1/2$ and the Bethe-lattice value $\nu=1$ suggests the latter, boundary driven mechanism is responsible for the transition.
    In the latter mechanism, $\nu$ describes the divergence of the boundary layer as the transition is approached, $k_0\sim(T_c-T)^{-\nu}$.

    \subsection{Numerical results on memory time} \label{sec:memory_time}
    
    In this subsection we present numerical results for the memory time of the nonreciprocal majority CA for branching ratio $K=3$ and weight $R=2$. The system is initialized in the uniform $+1$ configuration and evolved under the noisy CA dynamics with noise rate $T$ [\autoref{eq:noise}]. Memory time is measured by taking $n$ independent realizations of the CA dynamics and constructing the average $\langle \sigma_{\mathrm{root}}(t) \rangle$ as an estimator for $\overline{\sigma}_{\mathrm{root}}(t)$. From this estimator, the memory time is obtained by fitting
    \begin{equation}
    \langle \sigma_{\mathrm{root}}(t) \rangle = \exp \left(- \frac{t}{\tau_\mathrm{mem}} \right)
    \end{equation}
    and extracting $\tau_\textrm{mem}$.
    
\begin{figure}
        \centering
        \includegraphics[width=\linewidth]{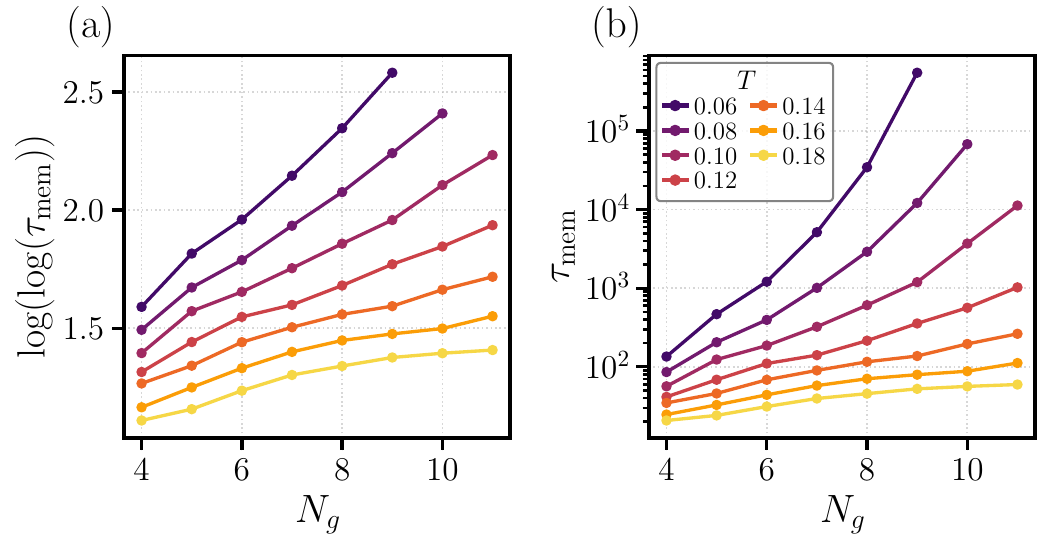}
        \caption{Root memory time as a function of the number of generations
        $N_g$ for the unbiased noisy CA with $R=2$ and $K=3$. 
        (a) The curves of $\log(\log(\tau_\textrm{mem}))$ are approximately linear in $N_g$ for $T<0.13$, indicating double-exponential growth of the memory time in the memory phase.
        (b) On a semilog plot, the curves have positive curvature for $T<0.12$ and negative curvature for $T>0.14$, consistent with $0.12 \lesssim T_c \lesssim 0.14$ as found from the static analysis.}
        \label{fig:unbiased_mem}
    \end{figure}

    In \autoref{fig:unbiased_mem}, we present numerical results for the memory time of the unbiased noisy CA with $R=2$, $K=3$. Plotting $\log ( \log (\tau_\textrm{mem}))$ vs. $N_g$, as in \autoref{fig:unbiased_mem}(a), results in an approximately linear curve, consistent with the predicted double-exponential growth of the memory time with $N_g$, also indicating stretched-exponential growth with $N_s$.
    In \autoref{fig:unbiased_mem}(b), the data for $T<0.12$ show positive curvature on a semilog plot, indicating that $\tau_\mathrm{mem}$ is superexponential in $N_g$. Similarly, the data for $T>0.14$ show negative curvature, so $\tau_\mathrm{mem}$ is subexponential in $N_g$.
    From this plot we estimate the critical temperature to be $0.12 \lesssim T_c \lesssim 0.14$, which agrees with the critical temperature extracted from collapses obtained from the steady state of the system.
    
    Taken together, the numerical results in this section confirm the predictions from the self-consistent analysis of \autoref{sec:CA_dynamics_arguments}, and that the noisy CA has an intrinsically active phase with LRO at low $T$. Furthermore, they show that the phase loses its static and dynamical properties at the same value of $T_c$.

    \section{Instability to biased noise} \label{sec:bias}
    We now discuss the behavior of the CA under biased noise, for which the update step becomes
    \begin{equation}\label{eq:biased_noise}
        \tilde{f}_i(\sigma(t)) =
        \begin{cases}
            f_i(\sigma(t)), & \text{with probability } 1-T, \\[4pt]
            \pm 1, & \text{ with probability } T\,\dfrac{1 \pm h}{2},
        \end{cases}
    \end{equation}
    where, as in \autoref{sec:CA_definition}, $T \in [0,1]$ is the noise strength, and we refer to $h \in [-1,1]$ as the noise bias. This construction applies to both the synchronous and asynchronous variants of the CA. The parameters $T$ and $h$ are analogous to the temperature and magnetic field in an Ising model.
    
    In this section we show that the self-consistency argument of \autoref{sec:CA_dynamics_arguments} breaks down under biased noise: the strong separation of timescales between generations cannot be maintained indefinitely. It does, however, remain self-consistent up to a finite generation $k^*\sim\ln(1/h)$, so that the memory time is stretched-exponential in the number of spins up to this scale. Since $k^*$ diverges as $h\to0$, the self-consistent picture is recovered for all $k>k_0$ under symmetric noise. This is reminiscent of partial self-correction in Haah's code~\cite{Haah2011, Bravyi_2011, Bravyi2013}, Michnicki's welded code~\cite{Michnicki2012, Michnicki2014, Siva2017}, and layer codes~\cite{WilliamsonBaspin2024, Gu2026, Williamson2025}, and  of the metastability that occurs in the Higgs phase of 3d $\mathbb{Z}_2$ gauge theory~\cite{Stahl2026}. We present numerical results consistent with this picture in \autoref{sec:CA_biased_numerics}.

    \subsection{Self-consistency argument under biased noise}\label{sec:self_consistancy_biased}
    For $h\neq0$, the noise in \autoref{eq:biased_noise} favours one sign, breaking the global spin-flip symmetry. The rates of errors and recoveries of a subtree state then depend on the sign of its parent, so each generation is described by two sets of rates rather than one.
    
    As in \autoref{sec:separation-of-timescales}, we define these rates through the alignment variables $\overline{s}_i$, with the change being that the rates are now resolved by the state of the parent. For a generation-$k$ site $i$ and $\mu\in\{+,-\}$, let $T_i^{\pm,\mu}(t)$ be the total time up to $t$ during which $\overline{s}_i=\pm1$ and $\overline{\sigma}_{\mathsf{pa}(i)}=\mu$, and let $N_i^{\pm,\mu}(t)$ be the number of times $\overline{s}_i$ changes sign from $\pm1$ with $\overline{\sigma}_{\mathsf{pa}(i)}=\mu$ immediately beforehand. We define the error and recovery rates of generation $k$ with a parent in state $\mu$ as
    \begin{equation}\label{eq:rates_biased}
        \tilde\epsilon_k^\mu := \lim_{t\to\infty}\frac{N_i^{+,\mu}(t)}{T_i^{+,\mu}(t)}, \qquad
        \tilde r_k^\mu := \lim_{t\to\infty}\frac{N_i^{-,\mu}(t)}{T_i^{-,\mu}(t)} .
    \end{equation}
    
    We make the same separation of timescales assumption as in \autoref{sec:separation-of-timescales}, now required to hold in both sectors. That is, we assume
    \begin{equation}\label{eq:sep_biased}
        \tilde\epsilon_k^{\mu}\gg\tilde\epsilon_{k+1}^{\nu}, \qquad \tilde r_k^{\mu}\gg\tilde r_{k+1}^{\nu}, \qquad \tilde r_k^{\mu}\gg\tilde\epsilon_{k+1}^{\nu},
    \end{equation}
    for all $\mu,\nu\in\{+,-\}$. The consequences derived in \autoref{sec:separation-of-timescales} then carry over directly. Therefore, separately in each sector, the parent's contributions to the rates in \autoref{eq:rates_biased} are negligible, so that $\tilde\epsilon_k^\mu\simeq\epsilon_k^\mu$ and $\tilde r_k^\mu\simeq r_k^\mu$. Here $\epsilon_k^\mu$ and $r_k^\mu$ are the rates of errors and recoveries of $\overline{\sigma}_i$ itself, with its parent fixed at $\mu$.

    On the timescales relevant to generation $k$, the parent's subtree state can therefore be treated as fixed, and each subtree state switches between being aligned and anti-aligned with its parent as a two-state process. We define the coarse-grained domain-wall density $\rho_k^\mu$ as the fraction of time that a generation-$k$ subtree state spends anti-aligned with its parent, which is in a state $\overline{\sigma}_{\mathsf{pa}(i)}=\mu$. For this two-state process,
    \begin{equation}\label{eq:rho_pm}
        \rho_k^\mu \simeq \frac{\epsilon_k^\mu}{\epsilon_k^\mu+r_k^\mu}.
    \end{equation}
    For $h=0$ the two densities coincide, $\rho_k^\pm=\rho_k$. For $h>0$ the noise favours $+1$, so we expect $\rho_k^->\rho_k^+$.

    The transition pathways framework of \autoref{sec:CA_transition_pathways} also carries over, since it relies  only on the separation of timescales, but the rates of each stage now depend on the signs involved. After each flip of $\overline{\sigma}_i$, its child subtrees rapidly relax to a steady state conditioned on the new value of $\overline{\sigma}_i$. In this steady state, siblings are independent, and each is anti-aligned with $i$ with probability $\rho_{k-1}^{\overline{\sigma}_i}$, and is resampled at the attempt frequency $\epsilon_{k-1}^{\overline{\sigma}_i}+r_{k-1}^{\overline{\sigma}_i}$.
    
    Since $\overline{\sigma}_i=\mu$ before an error and $\overline{\sigma}_i=-\mu$ before a recovery, the argument of \autoref{sec:CA_timescales} gives
    \begin{align}
        \epsilon_k^\mu &\sim \bigl(\epsilon_{k-1}^{\mu}+r_{k-1}^{\mu}\bigr)\bigl(\rho_{k-1}^{\mu}\bigr)^{\alpha^*}, \label{eq:creation_biased}\\
        r_k^\mu &\sim \bigl(\epsilon_{k-1}^{-\mu}+r_{k-1}^{-\mu}\bigr)\bigl(\rho_{k-1}^{-\mu}\bigr)^{\beta^*}. \label{eq:destruction_biased}
    \end{align}
    Errors and recoveries therefore involve opposite sectors at generation $k-1$, and, unlike for symmetric noise, have different attempt frequencies.
    
    Under symmetric noise, $\epsilon_k<r_k$ holds at every generation, so that $\rho_k\sim\epsilon_k/r_k$ and $\epsilon_k+r_k\sim r_k$. Under biased noise this is no longer guaranteed, and in particular $\epsilon_k^-<r_k^-$ may fail in the disfavoured sector. At low $T$, for finite small $k$, $\rho_k^\pm=\rho_k+O(h)$. Given a suitable (finite) $k_0$ for symmetric noise, the same $k_0$ therefore satisfies $\epsilon_{k_0}^\mu<r_{k_0}^\mu$ in both sectors for sufficiently small $h$. We define $k^*>k_0$ as the first generation at which $\epsilon_k^\mu\geq r_k^\mu$ for either $\mu$, and restrict to $k_0\leq k<k^*$. In this regime we may again neglect $\epsilon_{k-1}^\mu$ in the attempt frequencies. Combining the two recursion relations in \autoref{eq:creation_biased} and \autoref{eq:destruction_biased} gives
    \begin{equation}\label{eq:rho_recursion_biased}
        \rho_k^\mu \sim \frac{r_{k-1}^{\mu}}{r_{k-1}^{-\mu}}\,\frac{\bigl(\rho_{k-1}^{\mu}\bigr)^{\alpha^*}}{\bigl(\rho_{k-1}^{-\mu}\bigr)^{\beta^*}}, \qquad
        \frac{r_k^{-}}{r_k^{+}} \sim \frac{r_{k-1}^{+}}{r_{k-1}^{-}}\left(\frac{\rho_{k-1}^{+}}{\rho_{k-1}^{-}}\right)^{\beta^*}.
    \end{equation}
    
    These recursions can be decoupled by considering the product and the ratio of the two coarse-grained domain-wall densities. In the product, the attempt frequencies cancel, giving
    \begin{equation}\label{eq:product_recursion}
        \rho_k^{+}\rho_k^{-} \sim \bigl(\rho_{k-1}^{+}\rho_{k-1}^{-}\bigr)^{R},
    \end{equation}
    which has the same form as the recursion for symmetric noise. Following \autoref{sec:CA_timescales}, the product therefore decays double-exponentially, $\rho_k^{+}\rho_k^{-}\sim(\tilde\rho_{k_0}^{+}\tilde\rho_{k_0}^{-})^{R^{k-k_0}}$. 
    
    Now considering the ratio, writing $L_k=\ln(\rho_k^-/\rho_k^+)$ and $M_k=\ln(r_k^-/r_k^+)$, we have two coupled recursions for these variables:
    \begin{equation}\label{eq:ratio_recursion}
        L_k = Q\,L_{k-1}+2M_{k-1}, \qquad M_k=-M_{k-1}-\beta^*L_{k-1},
    \end{equation}
    with $Q=\alpha^*+\beta^*$. For symmetric noise, $L_k=M_k=0$ at every generation. For $h\neq0$, \autoref{eq:ratio_recursion} can be written as
    \begin{equation}
        \begin{pmatrix} L_k \\ M_k \end{pmatrix}
        = \mathcal{A}\begin{pmatrix} L_{k-1} \\ M_{k-1} \end{pmatrix},
        \qquad
        \mathcal{A}=\begin{pmatrix} Q & 2 \\ -\beta^* & -1 \end{pmatrix}.
    \end{equation}
    The eigenvalues of $\mathcal{A}$ satisfy $\lambda^2-(Q-1)\lambda-R=0$, where we have used $Q-2\beta^*=\alpha^*-\beta^*=R$. At large $k$ the solution is dominated by the larger eigenvalue of $\mathcal{A}$,
    \begin{equation}\label{eq:lambda_plus}
        \lambda_+=\frac{(Q-1)+\sqrt{(Q-1)^2+4R}}{2},
    \end{equation}
    which satisfies $Q>\lambda_+ > R$. The other eigenvalue has magnitude $R/\lambda_+<1$, so its contribution decays, and at sufficiently large $k$,
    \begin{equation}
        L_k\simeq \tilde L_{k_0}\,\lambda_+^{k-k_0},
    \end{equation}
    where $\tilde L_{k_0}=O(h)$ is an effective initial log-ratio, defined analogously to $\tilde\rho_{k_0}$ in \autoref{eq:rho_tilde_k_0}.
    Combining the product and the ratio, the two domain-wall densities are
    \begin{equation}\label{eq:rho_pm_solution}
        \rho_k^\pm \sim \bigl(\tilde\rho_{k_0}^{+}\tilde\rho_{k_0}^{-}\bigr)^{R^{k-k_0}/2}\,\exp\!\Bigl(\mp\tfrac{1}{2}\tilde L_{k_0}\lambda_+^{k-k_0}\Bigr).
    \end{equation}
    
    For $h>0$, $\rho_k^+$ decays double-exponentially with $k$, while for $\rho_k^-$ the two factors in \autoref{eq:rho_pm_solution} compete: the first decays double-exponentially with base $R$, while the second grows double-exponentially with base $\lambda_+>R$. For small $h$, the disfavoured density $\rho_k^-$ therefore initially decays with $k$, but eventually grows, reaching order one when the two exponents become comparable, at
    \begin{equation}\label{eq:k_star}
        k^* \simeq k_0+\frac{\ln\!\bigl[\,\bigl|\ln(\tilde\rho_{k_0}^{+}\tilde\rho_{k_0}^{-})\bigr|/\tilde L_{k_0}\bigr]}{\ln(\lambda_+/R)} \sim \frac{\ln(1/h)}{\ln(\lambda_+/R)}.
    \end{equation}
    From the definition of $\rho_k^-$, this $k^*$ coincides with the generation at which $\epsilon_k^-<r_k^-$ breaks down. 
    For $k_0\leq k<k^*$, the bias enters $\ln\rho_k^\pm$ only as a subleading correction, so that both densities decay approximately double-exponentially with $k$.
    The ratios in \autoref{eq:ratio_eps}--\autoref{eq:ratio_eps_r} are then small in both sectors, and the separation of timescales is recovered self-consistently.
    
    As $k$ approaches $k^*$, however, the bias becomes significant and $\rho_k^-$ starts to increase, becoming of order one at $k^*$. The ratios for the disfavoured sector are then no longer small, and the separation of timescales fails. A tree with $N_g\lesssim k^*$ therefore still has a memory time that is stretched-exponential in the number of spins, but we do not expect this to persist for $N_g\gtrsim k^*$. The CA is therefore not robust to biased noise, although the system size up to which its memory time grows as a stretched exponential in the number of spins diverges as $h\to0$.

    \subsection{Numerical results for memory time under biased noise}\label{sec:CA_biased_numerics}
    
    We now present numerical results for the memory time of the CA under biased noise, for $K=3$, $R=2$ and $T=0.08$. The system is initialized in the uniform $+1$ configuration, with the bias favoring $-1$, so that the initial state is disfavored. The memory time is then the lifetime of the disfavored state, which is the state whose memory the bias limits.
    
    As in \autoref{sec:memory_time}, we estimate $\overline{\sigma}_{\mathrm{root}}(t)$ by averaging $\sigma_{\mathrm{root}}(t)$ over $n$ independent realizations, where here $n$ is between 400 and 7500. Under biased noise, however, $\langle\sigma_{\mathrm{root}}(t)\rangle$ does not relax to zero at late times, but to a negative value set by the favored state. We therefore fit
    \begin{equation}
        \langle\sigma_{\mathrm{root}}(t)\rangle = (1+c)\exp\!\left(-\frac{t}{\tau_{\mathrm{mem}}}\right) - c,
        \label{eq:memory_fit_biased}
    \end{equation}
    where $-c$ is the late-time value of $\langle\sigma_{\mathrm{root}}(t)\rangle$, and extract $\tau_{\mathrm{mem}}$.
    
\begin{figure}
        \centering
        \includegraphics[width=\linewidth]{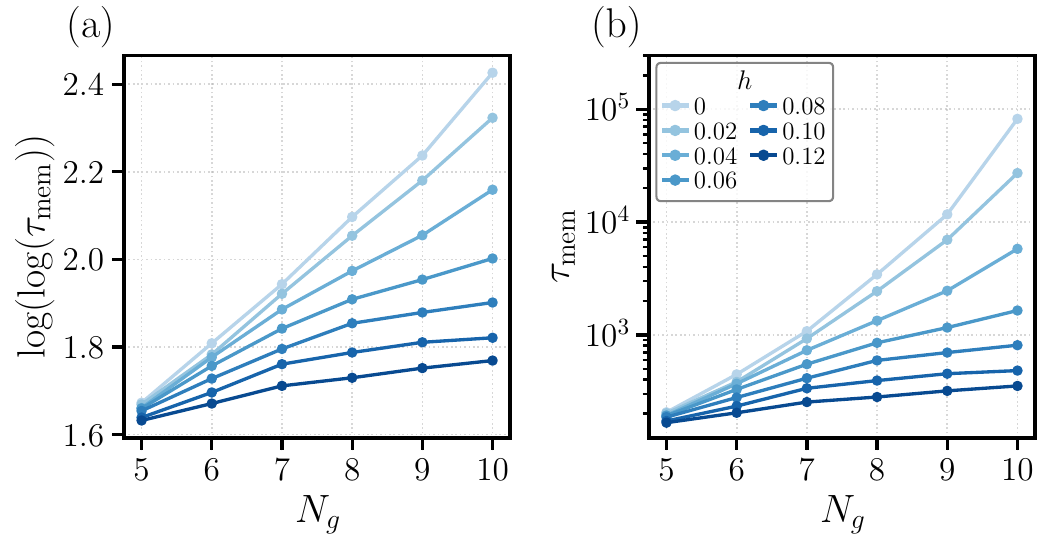}
        \caption{Root memory time as a function of the number of generations $N_g$ for the noisy CA with $R=2$ and $K=3$ at $T=0.08$, shown for several values of the bias $h$.}
        \label{fig:biased_mem}
    \end{figure}

    \autoref{fig:biased_mem} shows the resulting memory times for $0\leq h\leq 0.12$. For $h\lesssim 0.02$, over the range of $N_g$ considered, $\log\log\tau_{\mathrm{mem}}$ grows approximately linearly in $N_g$ [\autoref{fig:biased_mem}(a)], as for unbiased noise, so the memory time closely resembles a stretched exponential. For larger bias this breaks down: $\log\log\tau_{\mathrm{mem}}$ grows sublinearly in $N_g$, and for $h\gtrsim 0.08$ the memory time grows subexponentially in $N_g$ [\autoref{fig:biased_mem}(b)].
    
    \section{Discussion} \label{sec:discussion}

    In this work, we have constructed a simple, spatially uniform cellular automaton on the Cayley tree whose steady state has long-range order, which cannot exist in the Ising model on the same geometry at any nonzero temperature. The construction rests on the observation that, on the tree, memory is lost not in the bulk but rather at the leaves, where errors form before propagating inward. The nonreciprocal majority vote pushes these errors back to the leaves by weighting each spin's parent  by a factor $R>1$ relative to its $K$ children. Keeping $R < K$ preserves linear erosion of finite islands in the bulk. The weighted majority vote therefore succeeds in the window $1<R<K$. 
    
    Within this window, the steady state satisfies the diagnostics of LRO as described in the introduction. First, the steady state spontaneously breaks the $\mathbb{Z}_2$ symmetry, meaning that each individual run persists in a state of nonzero magnetization until a rare event flips the entire tree. Second, the time between such rare events (the memory time) diverges as $\tau_\text{mem} \sim \exp(a N_s^b)$ with $b = \log_K(R)$. Because $R<K$, the exponent satisfies $b<1$ and the memory time is stretched-exponential in $N_s$. This is a parametric improvement of the memory time of the Ising model on the Cayley tree, which is at most polynomial in $N_s$~\cite{Martinelli_2004, Berger2005}. Third, the self-consistent model predicts two-point correlation functions that reach a nonzero plateau at long distances.
    
    Our analysis rests on three complementary pillars. First, we showed that the CA is a bulk eroder for $R < K$, establishing its ability to correct finite islands of errors away from the boundary. Second, we developed a self-consistency argument based on a hierarchy of generation-dependent timescales, which predicts that the coarse-grained domain-wall density and subtree-state error rate both vanish double-exponentially with the generation. The self-consistency breaks down precisely at $R = 1$, consistent with the known detailed-balance bound. Third, we verified these predictions numerically, observing a magnetized steady state and evidence of double-exponential scaling of the memory time with the number of generations. 
    
    We have also shown that the steady state of the CA supports a transition into a ferromagnetically ordered phase, which is absent in the equilibrium Ising model on the Cayley tree with free boundary conditions. Our finite-size analysis of the magnetization and variance extracts critical exponents close to $\beta = \nu = 1/2$. It is not too surprising that a phase transition of active dynamics can have equilibrium exponents, as Toom's rule has the same critical exponents as the 2d Ising model~\cite{Ray2024} and in fact any 2d active dynamics with Ising symmetry is expected to be in the same universality class~\cite{Grinstein1985}. What is surprising here is that the Ising model on the Cayley tree with open boundary conditions cannot realize these exponents because it has no LRO to lose, so the active dynamics realize a phase transition that cannot exist in equilibrium. The transition also differs structurally from the Bethe--Peierls transition, its closest equilibrium analogue. There, the leaves are held fixed and order decays inward from the boundary, while here the leaves have the lowest magnetization and order grows inward towards the root.
    
    It is instructive to compare our construction with Toom's rule. Toom's rule extends the ordered phase of the 2d Ising model to nonzero field, but the type of order is the same as in equilibrium. Our CA instead creates an ordered phase with no equilibrium counterpart at all, but the phase is not stable to biased noise. As shown in \autoref{sec:bias}, any nonzero bias $h$ introduces a crossover generation $k^*$ beyond which the separation of timescales fails and the memory time stops growing double-exponentially, with $k^*$ diverging as $h \to 0$. In this respect the CA resembles partially self-correcting memories~\cite{Haah2011, Bravyi_2011, Bravyi2013, Michnicki2012, Michnicki2014, Siva2017, WilliamsonBaspin2024, Gu2026, Williamson2025, Williamson2025, Stahl2026}, whose memory times grow with system size only up to a scale set by a perturbation.
    
    Several directions remain open. The most immediate is whether it is possible to modify the dynamics to make them stable to biased noise. Indeed, Toom's rule shows that this is possible in active dynamics in Euclidean space in dimensions $d>1$. The bulk erosion property suggests that our model is stable to biased noise within the bulk. However, \autoref{sec:self_consistancy_biased} shows that biased noise introduces errors at the leaves that get stronger towards the root, leading to memory failure in finite time.
    This motivates trying to find CA rules on the tree that are stable to generic noise. A second direction is a rigorous proof of the stretched-exponential memory time. A natural route is to make the hierarchy of timescales precise by bounding the inter-subtree correlations that we neglected in the self-consistent analysis.
    
    Another direction to explore is the behavior of the system at its critical point. Our numerical experiments find good finite-size scaling using the magnetization of the entire tree, which is dominated by the spins at and near the leaves. The peaks in $-d\langle |m_k| \rangle / dT$ in \autoref{fig:gen_resolved_transition} occur at approximately the same noise rate for different generations, suggesting a single transition, but whether all generations share the same critical exponents remains open. 
    
    It would also be valuable to describe how the system retains memory when initialized in an arbitrary fixed state. Our self-consistent analysis predicts that subtree states in generation $k$ have a memory time $\tau_k \sim \exp(a R^k)$, which diverges for large $k$. This suggests that the steady states of the nonreciprocal majority vote are arranged ultrametrically, as in mean-field spin glasses. Furthermore, the timescale to transition between different steady states corresponds to the ultrametric distance between those states, connecting the dynamics of the system to the structure of the steady states.
    
    Our model is limited to integer values of $R$, but it is straightforward to generalize to non-integer $R$. Our numerics suggest that memory failure occurs because $k_0$, the generation at which the recursion relation begins, diverges as $T\rightarrow T_c$, so that errors still form at the leaves. At the same time, we showed that bulk erosion fails when $R\geq K$. This leaves open the possibility that another form of memory failure, possibly with different critical phenomena, would occur as $R$ is tuned past some critical value $R_c$. 
    
    Our results also suggest future directions for studying quantum memories. The constructions of Tsirelson and G\'acs have inspired recent proposals for local quantum error correction~\cite{Balasubramanian2026, Duennweber2026}, but they are complex. The simplicity of the majority-vote CA motivates looking for simpler quantum decoders, possibly in non-Euclidean geometries. Furthermore, these geometries are increasingly within experimental reach, in both cold-atom platforms~\cite{Bentsen2019, Periwal2021} and reconfigurable atom arrays~\cite{Bluvstein2022, Bluvstein2024}, which provide approaches to tree-like geometries and interactions. Since our dynamics are not generated by any Hamiltonian, it is natural to think of them as arising from the interplay of measurement and feedback.
    
    More broadly, our results show that simple, spatially uniform active rules can protect order in discrete space where it is impossible in equilibrium.

    \section*{Acknowledgments}
    We thank Ethan Lake, Yaodong Li, Nicholas
    O’Dea, Benedikt Placke and Tibor Rakovszky for useful discussions.  
    Z.T. was supported by the Office of Naval Research Young Investigator Program (ONR YIP) under Award Number N000142412098.
    C.S. and V.K. were supported by the US Department of Energy, Office of Science under Award No DE-SC0025934. V.K. also acknowledges support from the Packard Fellowship in Science and Engineering.  
    
    \emph{AI disclosure}: The authors formulated the questions, models, and numerical experiments in this project. We used ChatGPT and Claude models to search for relevant literature, run numerical experiments, sharpen mathematical arguments, and revise and edit our text and figures.

    \bibliography{references} 
    
    \appendix
    
    \section{Subtree-state dynamics for $K+R$ even}\label{app:even}

    In \autoref{sec:separation-of-timescales} and \autoref{sec:CA_transition_pathways} we restricted to $K+R$ odd. In this appendix we discuss how the same picture holds for $K+R$ even. The key difference is that a bulk site $i$ can then have zero local field in the subtree configuration, $h_i(\overline{\sigma})=0$. This happens when exactly $\alpha^*=(K+R)/2$ of its children disagree with $\overline{\sigma}_{\mathsf{pa}(i)}$, or equivalently when $\beta^*=(K-R)/2$ of them agree with it.
    
    We call such a site \emph{marginal}. At a marginal site, the subtree state $\overline{\sigma}_i$ follows the bare spin $\sigma_i$, and so oscillates rapidly as $\sigma_i$ fluctuates under noise, on a timescale $\sim 1/T$. The alignment variable $\overline{s}_i$ in \autoref{eq:domain_wall_def} then changes sign repeatedly, even though none of the children have changed subtree states. These fast oscillations do not reflect the slow subtree-state dynamics, but would dominate the counts in \autoref{eq:rate_def}.
    
    To remove them, we instead consider the sign of the local field, which does not depend directly on $\sigma_i$,
    \begin{equation}
        \hat{\sigma}_i := \mathrm{sgn}\,h_i(\overline{\sigma}) \in \{-1,0,+1\}.
    \end{equation}
    Since $\overline{\sigma}$ is a fixed point, $\hat{\sigma}_i=\overline{\sigma}_i$ whenever $h_i(\overline{\sigma})\neq0$, while $\hat{\sigma}_i=0$ at a marginal site regardless of the bare spin. At a marginal site, $\overline{\sigma}_i$ simply tracks the fluctuating bare spin, and so no longer provides a useful coarse-grained description of the dynamics. We therefore work with $\hat{\sigma}^{*}_i(t)$, defined as the most recent nonzero value of $\hat{\sigma}_i$ up to time $t$, and the corresponding alignment variable
    \begin{equation}
        \hat{s}^{*}_i := \hat{\sigma}^{*}_i\,\hat{\sigma}^{*}_{\mathsf{pa}(i)}.
        \label{eq:s_star}
    \end{equation}
    These take only the values $\pm1$. If $i$ leaves the marginal state on the side from which it entered, $\hat{\sigma}^*_i$ is unchanged, and it changes only if $i$ leaves on the opposite side. If it instead returns to the side on which it entered, they are unchanged. For $K+R$ odd, bulk sites are never marginal, so $\hat{\sigma}^{*}_i=\overline{\sigma}_i$ and $\hat{s}^{*}_i=\overline{s}_i$. We use $\hat{\sigma}^{*}_i$ and $\hat{s}^{*}_i$ in place of $\overline{\sigma}_i$ and $\overline{s}_i$ throughout \autoref{sec:CA_dynamics_arguments} and \appref{app:parent_fixed}, so that the counts, times and rates in \autoref{eq:rate_def}--\autoref{eq:rate_split} are defined exactly as in the main text.
    
    The variable $\hat{s}^{*}_i$ differs from $\overline{s}_i$ only while $i$ or its parent is marginal. If marginal configurations have negligible probability, $\hat{s}^{*}_i=\overline{s}_i$ effectively all the time, and the analysis of \autoref{sec:CA_dynamics_arguments} applies to $\hat{s}^{*}_i$ unchanged. We now discuss how this is the case using the transition pathways of \autoref{sec:CA_transition_pathways}.
    
    For $K+R$ even, the minimally anti-aligned and minimally aligned configurations are both marginal. A marginal configuration is reached only when $\alpha^*$ or $\beta^*$ children are simultaneously anti-aligned with $i$, but is left as soon as one child subtree state changes, which occurs at rate $\gtrsim r_{k-1}$. By \autoref{eq:child_relaxation}, this is much faster than $\epsilon_k$ and $r_k$, so marginal configurations have negligible probability. Transitions are therefore limited by the rate at which $\alpha^*$ or $\beta^*$ children are simultaneously anti-aligned, as in \autoref{sec:CA_transition_pathways}, and the analysis from \autoref{sec:CA_timescales} onwards holds for both parities of $K+R$.

    \section{Justification for treating the parent as fixed}
    \label{app:parent_fixed}

    In this appendix we derive the bound in \autoref{eq:parent_bound}, which states that
    \begin{equation}
    \frac{\epsilon_k^{(\mathrm{pa})}}{\tilde{\epsilon}_k},\ \frac{r_k^{(\mathrm{pa})}}{\tilde{r}_k}
        \;\leq\; 2\tilde{\epsilon}_{k+1}\left(\frac{1}{\tilde{\epsilon}_k} + \frac{1}{\tilde{r}_k}\right) \ll 1.
    \end{equation}
    This shows that the parent contributes negligibly to the rates $\tilde{\epsilon}_k$ and $\tilde{r}_k$ defined in \autoref{eq:rate_def}, so that $\tilde{\epsilon}_k \simeq \epsilon_k$ and $\tilde{r}_k \simeq r_k$. The key consequence of this is that under the separation of timescales assumption we can treat the parent's subtree state as fixed when considering the relevant timescales at generation $k$. 
    
    Start by considering a generation-$k$ site $i$ over a long time window $[0, t]$, and use the counts $\mathcal{N}^{\pm}_i(t)$ and times $\mathcal{T}^{\pm}_i(t)$ introduced in \autoref{sec:separation-of-timescales}. The argument has three steps. We first bound how often the parent flips, then determine how often $i$ errors and recovers, and finally compare the two.
    
    Each sign change of $\overline{s}_i$ occurs in an update in which exactly one of $\overline{\sigma}_i$ or $\overline{\sigma}_{\mathsf{pa}(i)}$ flips. We accordingly write $\mathcal{N}^{\pm}_i = \mathcal{N}^{\pm,\mathrm{self}}_i + \mathcal{N}^{\pm,\mathrm{pa}}_i$. The rates in \autoref{eq:rate_split} are then defined as in \autoref{eq:rate_def}, with $\mathcal{N}^{\pm}_i$ replaced by the corresponding contribution. For example,
    \begin{equation}
        \epsilon_k = \lim_{t \to \infty} \frac{\mathcal{N}^{+,\mathrm{self}}_i(t)}{\mathcal{T}^{+}_i(t)}, \qquad
        \epsilon_k^{(\mathrm{pa})} = \lim_{t \to \infty} \frac{\mathcal{N}^{+,\mathrm{pa}}_i(t)}{\mathcal{T}^{+}_i(t)},
    \end{equation}
    and similarly for $r_k$ and $r_k^{(\mathrm{pa})}$. Since the time spent in each state cancels,
    \begin{equation}
        \frac{\epsilon_k^{(\mathrm{pa})}}{\tilde{\epsilon}_k} = \lim_{t\to\infty} \frac{\mathcal{N}^{+,\mathrm{pa}}_i(t)}{\mathcal{N}^{+}_i(t)}, \qquad
        \frac{r_k^{(\mathrm{pa})}}{\tilde{r}_k} = \lim_{t\to\infty} \frac{\mathcal{N}^{-,\mathrm{pa}}_i(t)}{\mathcal{N}^{-}_i(t)}.
        \label{eq:app_ratio}
    \end{equation}
    These ratios are the fractions of the errors and recoveries of $i$ that are caused by its parent. Our goal is therefore to show that they are small.
    
    Since each alignment variable takes only the values $\pm 1$, its sign changes alternate in direction. For every site, errors and recoveries therefore differ in number by at most one,
    \begin{equation}
        \big|\mathcal{N}^{+}_i(t) - \mathcal{N}^{-}_i(t)\big| \leq 1 .
        \label{eq:app_alternation}
    \end{equation}
    This property will be useful when bounding relevant quantities.
    
    \medskip
    \noindent\textbf{Number of parent flips.} To show that $\epsilon_k^{(\mathrm{pa})}$ is small compared to $\tilde{\epsilon}_k$, we first bound how often $\overline{\sigma}_{\mathsf{pa}(i)}$ flips.
    
    Let $i_m$ be the ancestor of $i$ at generation $m>k$, and $F_m(t)$ the number of flips of $\overline{\sigma}_{i_m}$ in $[0,t]$, so that the number of parent flips is $F(t)=F_{k+1}(t)$. Each flip of $\overline{\sigma}_{i_m}$ either changes the sign of $\overline{s}_{i_m}$ or coincides with a flip of $\overline{\sigma}_{i_{m+1}}$. Writing $\mathcal{N}^{\pm}_m(t)$ for the counts of $\overline{s}_{i_m}$ and using \autoref{eq:app_alternation}, this gives
    \begin{equation}
        F_m(t) \leq \mathcal{N}^{+}_m(t) + \mathcal{N}^{-}_m(t) + F_{m+1}(t) \leq 2\,\mathcal{N}^{+}_m(t) + 1 + F_{m+1}(t).
    \end{equation}
    The root has no parent, so we give it a fictitious fixed parent, in which case every flip of the root changes the sign of its alignment variable and $F_{N_g}(t)\leq 2\,\mathcal{N}^{+}_{N_g}(t)+1$. Iterating up to the root, and using $\mathcal{N}^{+}_m(t) \simeq \tilde{\epsilon}_{m}\, \mathcal{T}^{+}_m(t) \leq \tilde{\epsilon}_{m}\, t$ at large $t$ by \autoref{eq:rate_def}, we find
    \begin{equation}
        \lim_{t\to\infty} \frac{F(t)}{t} \leq 2\sum_{m=k+1}^{N_g}\tilde{\epsilon}_m \simeq 2\tilde{\epsilon}_{k+1},
        \label{eq:app_parent_flips}
    \end{equation}
    where the final step uses $\tilde{\epsilon}_m \gg \tilde{\epsilon}_{m+1}$ from \autoref{eq:timescale_ansatz}. Note that the recovery rates do not appear. A subtree state can only recover after it has erred, so a large recovery rate shortens its anti-aligned periods without increasing their number.
    
    \medskip
    \noindent\textbf{Counting cycles.} By \autoref{eq:rate_def}, $\mathcal{T}^{+}_i \simeq \mathcal{N}^{+}_i/\tilde{\epsilon}_k$ and $\mathcal{T}^{-}_i \simeq \mathcal{N}^{-}_i/\tilde{r}_k$ at large $t$, with $\mathcal{T}^{+}_i + \mathcal{T}^{-}_i = t$. Together with \autoref{eq:app_alternation}, this gives
    \begin{equation}
        \lim_{t\to\infty} \frac{\mathcal{N}^{+}_i(t)}{t} = \lim_{t\to\infty} \frac{\mathcal{N}^{-}_i(t)}{t} = \frac{1}{\tilde{\epsilon}_k^{-1} + \tilde{r}_k^{-1}} .
        \label{eq:app_cycles}
    \end{equation}
    That is, $i$ errs and recovers once per cycle of mean duration $\tilde{\epsilon}_k^{-1} + \tilde{r}_k^{-1}$.
    
    \medskip
    \noindent\textbf{Bound.} Each parent flip changes the sign of $\overline{s}_i$ at most once, and not at all if $\overline{\sigma}_i$ flips in the same update, so $\mathcal{N}^{+,\mathrm{pa}}_i(t) + \mathcal{N}^{-,\mathrm{pa}}_i(t) \leq F(t)$, and in particular each term is at most $F(t)$. Dividing by $\mathcal{N}^{\pm}_i(t)$ and combining \autoref{eq:app_ratio}, \autoref{eq:app_parent_flips} and \autoref{eq:app_cycles}, we find
    \begin{equation}
        \frac{\epsilon_k^{(\mathrm{pa})}}{\tilde{\epsilon}_k},\ \frac{r_k^{(\mathrm{pa})}}{\tilde{r}_k}
        \;\leq\; 2\tilde{\epsilon}_{k+1}\left(\frac{1}{\tilde{\epsilon}_k} + \frac{1}{\tilde{r}_k}\right)
        = \frac{2\tilde{\epsilon}_{k+1}}{\tilde{\epsilon}_k} + \frac{2\tilde{\epsilon}_{k+1}}{\tilde{r}_k}.
    \end{equation}
    Both terms are small by \autoref{eq:timescale_ansatz}, which establishes \autoref{eq:parent_bound}.

    \section{Exact calculations of subtree domain-wall densities for small trees}\label{app:nucleation_calculation}

    In this appendix we derive \autoref{eq:rho2} and \autoref{eq:rho3}. We consider a subtree whose root $i$ has its parent spin fixed to $+1$, with asynchronous updates in which each site is updated at unit rate. Noise then flips a given spin at rate $T/2$.
    
    At $T=0$ the subtree is absorbed into a fixed point, at which subtree states and spins coincide. For $T\to0$, transitions between fixed points are triggered by a single noise event followed by a $T=0$ relaxation, while processes involving two noise events contribute at higher order in $T$. The dynamics therefore reduces to a Markov chain on fixed points, with rates 
    \begin{equation}
    W(\overline{\sigma}\to \overline{\sigma}')=\frac{T}{2}\sum_i \mathcal{P}_i(\overline{\sigma}\to \overline{\sigma}') + O(T^2)
    \end{equation}
    where $\mathcal{P}_i$ is the probability that the $T=0$ dynamics started from $\overline{\sigma}$ with $\sigma_i$ flipped is absorbed into $\overline{\sigma}'$. All rates are proportional to $T$, so the stationary distribution of this chain is independent of $T$.
    
    To leading order in $T$, no further noise acts during the relaxation, so each update deterministically sets a spin to its majority value. The relaxation is therefore random only through the order in which sites are updated. Consider a site $i$, and $m$ other sites, and let $n$ be the number of the latter that update before $i$ first does. Since all sites are chosen with equal probability to be updated, the order of the first updates of all $m+1$ sites is uniformly random, so that
    \begin{equation}\label{eq:race}
        P(n\geq l)=\frac{m-l+1}{m+1}.
    \end{equation}

    \subsection{Generation 2 subtree}
    For a depth-2 subtree there are only two fixed points, since at a fixed point every leaf agrees with its parent. The subtree is therefore either fully aligned ($A$) or fully anti-aligned ($B$) with its parent. Denoting the transition rates between these by $W(A\to B)$ and $W(B\to A)$, the stationary distribution of this two-state system gives
    \begin{equation}\label{eq:rho_2_W}
        \rho_2 = \frac{W(A\to B)}{W(A\to B)+W(B\to A)}.
    \end{equation}
    
    Starting from $A$, noise on a single leaf cannot cause a transition, since flipping the central site requires at least $\alpha^*\geq2$ anti-aligned children. A transition instead occurs when noise flips the central site and at least $\alpha^*$ leaves copy it before it next updates, so that by the tie rule it does not flip back. Using \autoref{eq:race} with $m=K$, this gives
    \begin{equation}
        W(A\to B)=\frac{T}{2}\,\frac{K+1-\alpha^*}{K+1}.
    \end{equation}
    Starting from $B$, two kinds of single noise event can lead to a transition. The first is the analogue of the process above: noise flips the central site to $+1$, and at least $\beta^*$ leaves copy it before it next updates, which occurs with probability $(K+1-\beta^*)/(K+1)$. The second occurs only when $K-R=1$. Noise setting a single leaf to $+1$ raises the local field of the central site by $2$, to $h=R-K+2>0$, so it flips if it updates before the leaf reverts, which happens with probability $1/2$. The remaining leaves then follow. Since this can be initiated at any of the $K$ leaves, combining the contributions of the two mechanisms gives
    \begin{equation}
        W(B\to A)=\frac{T}{2}\left[\frac{K+1-\beta^*}{K+1}+\delta_{K-R,1}\,\frac{K}{2}\right].
    \end{equation}
    Substituting $W(A\to B)$ and $W(B\to A)$ into \autoref{eq:rho_2_W}, and using $\alpha^*+\beta^*=\tilde{K}$, where $\tilde{K}=K+1$ for $K+R$ odd and $\tilde{K}=K$ for $K+R$ even, gives \autoref{eq:rho2},
    \begin{equation}
        \rho_2 = \frac{K+1-\alpha^*}{2(K+1)-\tilde{K}+\delta_{K-R,1}\,K(K+1)/2}.
    \end{equation}
    
    \subsection{Generation 3 subtree}
    For a depth-3 subtree, the central site $i$ has $K$ children, each with $K$ leaves. Without loss of generality, we fix $\sigma_{\mathsf{pa}(i)}=+1$. At a fixed point every leaf agrees with its parent, and since $R<K$, each child $j\in\mathsf{ch}(i)$ can be either aligned or anti-aligned with $i$. We label fixed points by the number $c$ of children with $\sigma_j=-1$, so that the local field of the central site is $h_i=R+K-2c$. For $K+R$ odd this is never zero, and the fixed points split into two families,
    \begin{equation}
        A_c:\ \sigma_i=+1,\ c\leq\alpha^*-1, \qquad B_c:\ \sigma_i=-1,\ c\geq\alpha^*,
    \end{equation}
    where $\pi(A_c)$ and $\pi(B_c)$ denote the total stationary probability of the $\binom{K}{c}$ arrangements of the children, so that $\rho_3=\sum_c\pi(B_c)$.
    Each value of $c$ therefore labels a single family of fixed points. A single noise event changes $c$ by at most one. Noise on a leaf or a child affects at most one child, while noise on the central site alone causes no transition. The fixed points therefore form a chain in which transitions only connect neighboring values of $c$.
    
    We first consider transitions within the $A$ family, between $A_c$ and $A_{c+1}$ with $c+1\leq\alpha^*-1$. The local field of the central site remains positive throughout, so it acts as a fixed parent, and the child that changes evolves exactly as a depth-2 subtree, anti-aligning at rate $W(A\to B)$ and re-aligning at rate $W(B\to A)$. The same holds within the $B$ family by symmetry. Detailed balance then gives
    \begin{equation}
        \frac{\pi(A_{c+1})}{\pi(A_c)}=\frac{K-c}{c+1}\,\frac{W(A\to B)}{W(B\to A)}=\frac{K-c}{c+1}\,x_2,
    \end{equation}
    where $x_2=W(A\to B)/W(B\to A)=\rho_2/(1-\rho_2)$. Iterating from $A_0$, and applying the analogous argument to the $B$ family starting from $B_K$, gives
    \begin{equation}\label{eq:profiles}
        \pi(A_c)=\pi(A_0)\binom{K}{c}x_2^{c}, \qquad \pi(B_c)=\pi(B_K)\binom{K}{c}x_2^{K-c}.
    \end{equation}
    
    The two families are connected only by transitions between $A_{\alpha^*-1}$ and $B_{\alpha^*}$. A transition $A_{\alpha^*-1}\to B_{\alpha^*}$ begins when noise flips one of the $K-\alpha^*+1=\beta^*$ children at $+1$. The subsequent race of single-site updates then relaxes the subtree either back into $A_{\alpha^*-1}$, or into $B_{\alpha^*}$ with some probability $q$, so that
    \begin{equation}
        W(A_{\alpha^*-1}\to B_{\alpha^*})=\frac{T}{2}\,\beta^*\,q.
    \end{equation}
    Similarly, a transition $B_{\alpha^*}\to A_{\alpha^*-1}$ begins when noise flips one of the $\alpha^*$ children at $-1$, after which the subtree relaxes into $A_{\alpha^*-1}$ with probability $q'$, so that 
    
    \begin{equation}W(B_{\alpha^*}\to A_{\alpha^*-1})=\frac{T}{2}\,\alpha^*\,q'.
    \end{equation}
    
    These two relaxations are mirror images of one another. The only spins that can change during the relaxation are the central site $i$, the flipped child $j$, and the $K$ leaves of $j$, since the other children are held in place by their own aligned leaves. In both cases, these other children contribute $-R$ to the local field of $i$, exactly cancelling its parent, so that $h_i=\sigma_j$ and $i$ simply copies $j$. The two relaxations are therefore identical up to exchanging $+1$ and $-1$, which in turn means that $q=q'$. Detailed balance then gives
    \begin{equation}
    \beta^*\,\pi(A_{\alpha^*-1})=\alpha^*\,\pi(B_{\alpha^*}).
    \end{equation}
    Combining this with \autoref{eq:profiles}, and using $\alpha^*\binom{K}{\alpha^*}=\beta^*\binom{K}{\alpha^*-1}$, we have $\pi(B_K)=\pi(A_0)\,x_2^{R}$. Summing over each family of fixed points, and using $K-\alpha^*=\beta^*-1$, gives
    \begin{equation}
        1-\rho_3=\pi(A_0)\,P_{\alpha^*}(x_2), \qquad \rho_3=\pi(A_0)\,x_2^{R}\,P_{\beta^*}(x_2),
    \end{equation}
    where
    \begin{equation}
        P_{n}(x)=\sum_{c=0}^{n-1}\binom{K}{c}x^{c},
    \end{equation}
    and hence
    \begin{equation}
        \frac{\rho_3}{1-\rho_3}=x_2^{R}\,\frac{P_{\beta^*}(x_2)}{P_{\alpha^*}(x_2)}.
    \end{equation}

    \end{document}